\documentclass{article}

\usepackage{arxiv}

\usepackage[utf8]{inputenc}        
\usepackage[T2A]{fontenc}       
\usepackage[ukrainian]{babel}      

\makeatletter
\addto\extrasukrainian{%
  \def\cref@section@name{розд.}%
  \def\cref@equation@name{рівн.}%
  \def\cref@figure@name{рис.}%
  \def\cref@table@name{табл.}%
}
\makeatother

\usepackage{amsmath}
\usepackage{tempora}
\usepackage{cite}

\usepackage[unicode]{hyperref}
\usepackage{url}                   
\usepackage{booktabs}              
\usepackage{amsfonts}              
\usepackage{nicefrac}              
\usepackage{microtype}             
\usepackage{cleveref}              
\usepackage{graphicx}
\usepackage{doi}

\title{Interference of Atomic Wave-Packet Momentum Components in Bragg Scattering Robust Against Light-Pulse Amplitude Variations}

\newif\ifuniqueAffiliation
\uniqueAffiliationtrue

\ifuniqueAffiliation 
  \author{ \href{https://orcid.org/0000-0001-8554-0214}{\includegraphics[scale=0.06]{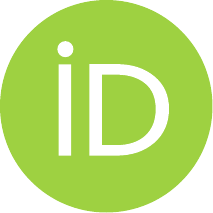}\hspace{1mm}V.~I.~Romanenko}\thanks{e-mail: vr@iop.kiev.ua}
    \\
    Institute of Physics of the National Academy of Sciences of
  Ukraine
  \\
  46, avenu
  Nauki, Kyiv, 03028, Ukraine\\
	\And
	\href{https://orcid.org/0000-0002-2896-021X}{\includegraphics[scale=0.06]{orcid.pdf}\hspace{1mm}L.~P.~Yatsenko} \\
          Institute of Physics of the National Academy of Sciences of
  Ukraine
  \\
  46, avenu
  Nauki, Kyiv, 03028, Ukraine\\
}

\renewcommand{\headeright}{A preprint}
\renewcommand{\undertitle}{A preprint}
\renewcommand{\shorttitle}{Interference of Atomic Wave-Packet Momentum Components \ldots{}}

\hypersetup{
  pdftitle={Interference of Atomic Wave-Packet Momentum Components in Bragg Scattering Robust Against Light-Pulse Amplitude Variations},
  pdfsubject={physics.atom-ph},
  pdfauthor={V.~I.~Romanenko, L.~P.~Yatsenko},
  pdfkeywords={atom optics, laser radiation, Bragg transition, radiation pressure, Floquet equations}
}

\date{}

\begin{document}

\sloppy


\maketitle

\begin{abstract}
  We investigate the interference of momentum components of a
  two-component atomic wave packet during Bragg scattering in the
  field of two pairs of long counter-propagating light pulses. We show
  that under certain atom--field interaction conditions—in particular,
  when the carrier frequencies of the light fields in one of the pairs
  are equal—the final population distribution of the output momentum
  components is virtually insensitive to variations in the light-pulse
  amplitudes. At the same time, this distribution depends on the
  relative phase of the initial wave-packet components, the phases of
  the light fields, and the pulse duration. We establish that when the
  quasienergies are degenerate prior to the interaction with the light
  fields, a three-component wave packet is formed at the end of the
  interaction, with two of its components having equal magnitudes and
  opposite directions of momentum. The influence of variations in the
  interaction parameters on the interference pattern is analyzed. We
  also separately consider the case where the initial wave packet
  consists of two components with equal magnitudes and opposite
  directions of momentum, and this symmetry is preserved after
  interaction with the light fields.
\end{abstract}

\keywords{atom optics \and laser radiation \and Bragg transition \and radiation pressure \and Floquet equations}

\tableofcontents

\section{Introduction}

Controlling atomic momentum using light fields forms the basis of many
techniques in atom optics and atom interferometry. Particularly
important are methods employing stimulated Raman and Bragg
transitions, which make it possible to coherently split atomic wave
packets, redirect their motion, and recombine their components to
observe interference. Crucially, when the light fields are
sufficiently far detuned from single-photon resonance, the population
of the excited electronic state remains small, thereby suppressing
coherence losses caused by spontaneous emission.

Resonant Raman $\pi/2$ and $\pi$ pulses act as beam splitters and
mirrors for atomic wave packets,
respectively~\cite{McGuirk2000}. Robust population transfer between
states can be achieved via adiabatic rapid passage through the Raman
resonance. Provided the adiabaticity condition is met, this technique
reduces sensitivity to variations in pulse amplitude and shape, as
well as to the sweep rate of the two-photon
detuning~\cite{Kotru2014,Kotru2015}.

An alternative approach relies on Bragg transitions, which change the
atomic momentum without altering the internal state of the atom. In
the standard geometry of two counter-propagating light fields, an
$n$th-order Bragg transition imparts a momentum transfer of
$2n\hbar k$, where $n$ can significantly exceed
unity~\cite{Chiow2011}. However, as with resonant Raman transitions,
the outcome of the atom--field interaction depends on the effective
coupling pulse area. Consequently, fluctuations in light intensity can
alter the wave-packet splitting ratio and reflection efficiency.

To mitigate this sensitivity, adiabatic rapid passage across the Bragg
resonance—implemented by sweeping the two-photon detuning in time—has
been employed~\cite{Kovachy2012}. Another strategy involves shaping
light pulses using quantum optimal control methods, which enhances the
robustness of Bragg transitions against variations in the interaction
parameters~\cite{Louie2023}.

In Ref.~\cite{Romanenko2026}, we proposed a scheme for changing the
atomic momentum via a Bragg transition driven by two pairs of
counter-propagating light pulses with different carrier
frequencies. The nearly adiabatic nature of the interaction ensures
that the momentum transfer is robust against variations in the pulse
amplitudes and carrier frequencies. Reference~\cite{Romanenko2026}
also demonstrated the possibility of splitting an atomic wave packet
in a regime where the frequency difference of the light fields in one
of the pairs matches the Bragg resonance.

In the present work, we investigate this regime for an atom initially
prepared in a coherent superposition of two momentum states. The
interaction with the light fields couples each of these initial states
to shared output states, causing the corresponding transition
amplitudes to interfere. As a result, the population distribution
among the output momentum components depends on the relative phase of
the initial two-component wave packet. The primary focus of this paper
is on the conditions under which this interference is robust against
variations in the light-pulse amplitudes. We show that for certain
interaction parameters—in particular, when the carrier frequencies of
the light fields in one of the pairs are equal—the output population
distribution is practically independent of the pulse amplitudes. At
the same time, it is governed by the relative phase of the initial
wave-packet components, the phases of the light fields, and the
interaction duration. We analyze the effect of parameter variations on
the interference pattern, as well as the formation of a
three-component wave packet associated with quasienergy degeneracy
prior to the interaction. We also separately examine the symmetric
case in which the initial momenta of the two components are equal in
magnitude and opposite in direction, and this symmetry is preserved
after the interaction with the light fields.

Unlike the interference between components corresponding to the ground
and excited internal states of the atom~\cite{Romanenko2025}, here the
interfering components carry different momenta within the same
internal state. Owing to the large single-photon detuning, the
excited-state population remains negligible, substantially reducing
the impact of spontaneous emission on the interference pattern.

The remainder of this paper is organized as
follows. Section~\ref{sec:main} introduces the basic equations of the
model. Section~\ref{sec:pulse-shape} describes the shape of the
light pulses, and Sec.~\ref{sec:adiabatic} outlines the adiabatic
elimination of the excited state. Section~\ref{sec:eigen} presents the
method for calculating the eigenvalues of the Floquet Hamiltonian,
while Sec.~\ref{sec:two-level} analyzes the resonant interaction of a
two-level atom with a light-pulse field. Section~\ref{sec:results}
contains the results of numerical simulations and their discussion,
and Sec.~\ref{sec:conclusions} summarizes our conclusions.

\section{Basic Equations}
\label{sec:main}

We consider a two-level atom interacting with the field of four light
pulses. The ground and excited states of the atom are denoted by
$|g\rangle$ and $|e\rangle$, respectively.

The light pulses propagate along the $Oz$ axis: pulses 1 and 2 travel
in the positive $z$ direction, while pulses 3 and 4 travel in the
opposite direction:
\begin{align}
  \mathbf{E}&=E_{1}(t)\mathbf{e}_{1}\cos(\omega_{1}t-k_{1}z+\varphi_{1})+
  E_{2}(t)\mathbf{e}_{2}\cos(\omega_{2}t-k_{2}z+\varphi_{2})+\mbox{}\nonumber\\
  &+E_{3}(t)\mathbf{e}_{3}\cos(\omega_{3}t+k_{3}z+\varphi_{3})+
  E_{4}(t)\mathbf{e}_{4}\cos(\omega_{4}t+k_{4}z+\varphi_{4}).
\label{E}
\end{align}
Here, $\mathbf{e}_{n}$ ($n = 1,\ldots,4$) is the unit polarization
vector of the $n$th pulse, $E_{n}(t)$ is the electric-field envelope
of the $n$th pulse, $\omega_{n}$ is its carrier frequency, $k_{n}$ is
the magnitude of the $z$-component of its wave vector, and
$\varphi_{n}$ is its initial phase.

Since the differences between the carrier frequencies of the light
pulses are small compared to the frequencies themselves, we henceforth
neglect the differences between the magnitudes of their wave vectors
and set $k_{1}=k_{2}=k_{3}=k_{4}=k$.

The evolution of the atomic state vector is governed by the Schr\"odinger equation:
\begin{equation}
  i\hbar\frac{\partial }{\partial t}|\Psi\rangle=(H_{0}-
  \mathbf{\widehat{d}E})|\Psi\rangle-
  i\hbar\frac{\gamma}{2}|e\rangle\langle{}e|\Psi\rangle.
\label{Sh}
\end{equation}
Here, $H_{0}$ is the free-atom Hamiltonian, $\widehat{\mathbf{d}}$ is
the atomic dipole moment operator, and $\gamma$ is the spontaneous
emission rate of the excited state. In what follows, we consider
sufficiently short light pulses with large detunings from the atomic
resonance, which allows us to neglect spontaneous emission and omit
the last term in Eq.~\eqref{Sh}.

The free-atom Hamiltonian has the form
\begin{equation}
H_{0}=\frac{\widehat{\mathbf{p}}^2}{2M}+\hbar\omega_{0}|e\rangle\langle{}e|\,,
\label{H0}
\end{equation}
where $\widehat{\mathbf{p}}$ is the atomic momentum operator and
$\omega_0$ is the transition frequency between the ground and excited
states. The energy of the ground internal state is taken as the zero
reference level.

In the coordinate representation, the state of the atom is written as
\begin{equation}
    \langle z|\Psi(t)\rangle=c_{e}(z,t)e^{-i\omega_{0}t}\left| e \right\rangle+c_{g}(z,t)
\left| g \right\rangle,
\label{Psi}
\end{equation}
where \(c_g(z,t)\) and \(c_e(z,t)\) are the translational-motion wave
functions associated with the respective internal states, and
\(\langle z|\) acts only on the translational-motion Hilbert space.

Let \(p_0=(n_0+\alpha)\hbar k\), where \(n_0\in\mathbb Z\) and
\(0\leq\alpha<1\). Absorption and stimulated emission of photons
change the momentum by \(\pm\hbar k\), so the field couples momentum
states \(|n;\alpha\rangle\) with eigenvalues
\(p_n=(n+\alpha)\hbar k\). Accordingly,
\begin{subequations}
  \label{cb}
\begin{align}
c_{g}(z,t)&=\sum\limits_{n=-\infty}^{+\infty}b_{g,n}(t)\left\langle z\right.\left|n;\alpha\right\rangle, \\
c_{e}(z,t)&=\sum\limits_{n=-\infty}^{+\infty}b_{e,n}(t)\left\langle z\right.\left|n;\alpha\right\rangle,
\end{align}
\end{subequations}
where \(\langle z|n;\alpha\rangle\propto\exp[i(n+\alpha)kz]\).  Here,
$\alpha$ is the fractional part of the initial atomic momentum in
units of $\hbar k$. In what follows, we set $\alpha = 0$ to simplify
the numerical modeling.

Substituting the expansions~\eqref{cb} into the Schr\"odinger
equation~\eqref{Sh} and applying the rotating-wave
approximation~\cite{Shore1990}, we obtain a system of equations for
the amplitudes of the momentum components:
\begin{subequations}
  \label{b}
  \begin{align}
     i\frac{\partial }{\partial t} b_{g,n}
    &=\delta_{\mathrm{rec}}n^{2}b_{g,n}+
        \frac{1}{2}\Omega_{1}b_{e,n+1}e^{i\delta_{1}t+i\varphi_{1}}+
    \frac{1}{2}\Omega_{2}b_{e,n+1}e^{i\delta_{2}t+i\varphi_{2}}+
    \frac{1}{2}\Omega_{3}b_{e,n-1}e^{i\delta_{3}t+i\varphi_{3}}
       +\mbox{}\nonumber\\
    &+\frac{1}{2}\Omega_{4}b_{e,n-1}e^{i\delta_{4}t+i\varphi_{4}},  \label{bg}\\
    i\frac{\partial }{\partial t} b_{e,n}
    &=\delta_{\mathrm{rec}}n^{2}b_{e,n}-i\frac{\gamma}{2}b_{e,n}
    + \frac{1}{2}\Omega_{1}^{*}b_{g,n-1}e^{-i\delta_{1}t-i\varphi_{1}}+
     \frac{1}{2}\Omega_{2}^{*}b_{g,n-1}e^{-i\delta_{2}t-i\varphi_{2}}+\mbox{}\nonumber\\
    &+ \frac{1}{2}\Omega_{3}^{*}b_{g,n+1}e^{-i\delta_{3}t-i\varphi_{3}}+
    \frac{1}{2}\Omega_{4}^{*}b_{g,n+1}e^{-i\delta_{4}t-i\varphi_{4}}\,.
                                         \label{be}
\end{align}
\end{subequations}
Here, $\Omega_{1}$, $\Omega_{2}$, $\Omega_{3}$, and $\Omega_{4}$ are
the Rabi frequencies of the respective light pulses:
\begin{align}
  \Omega_{1}&=-\frac{\left\langle g \right|\widehat{\mathbf{d}}\mathbf{e}_{1}\left| e \right\rangle
E_{1}}{\hbar}\,,\quad
 \Omega_{2}=-\frac{\left\langle g \right|\widehat{\mathbf{d}}\mathbf{e}_{2}\left| e \right\rangle
                E_{2}}{\hbar}\,,\\
  \Omega_{3}&=-\frac{\left\langle g \right|\widehat{\mathbf{d}}\mathbf{e}_{3}\left| e \right\rangle
E_{3}}{\hbar}\,,\quad
 \Omega_{4}=-\frac{\left\langle g \right|\widehat{\mathbf{d}}\mathbf{e}_{4}\left| e \right\rangle
                E_{4}}{\hbar}\,,
\end{align}
where $\delta_{\mathrm{rec}}=\hbar k^{2}/(2M)$ is the recoil frequency
and $\delta_{n}=\omega_{n}-\omega_{0}$ is the detuning of the carrier
frequency of the $n$th pulse from the atomic transition frequency.

\section{Shape of the Light Pulses}
\label{sec:pulse-shape}

We specify the time dependence of the Rabi frequencies in the form
\begin{equation}
\Omega_{n}=\Omega_{n0}F_{2}\left(\frac{t}{\tau}-t_{d,n} \right),\quad n=1,2,3,4,
\label{VV}
\end{equation}
where $\tau$ is the duration of each pulse, assumed identical for all
four pulses, and $t_{d,n}$ is the dimensionless time shift of the peak
of the $n$th pulse.

\begin{figure}[!ht]
  \centering
  \includegraphics[width=0.8\textwidth]{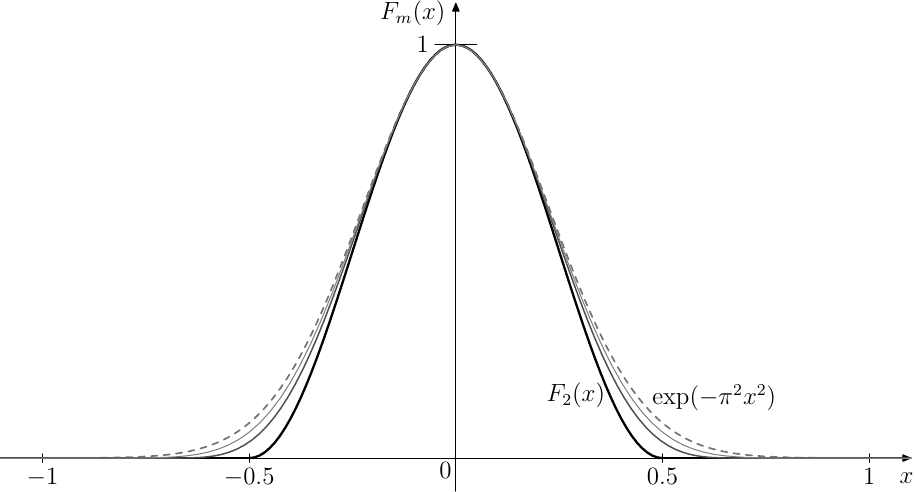}
  \caption{Functions $F_m(x)$ for $m=2, 4, 8$ (solid curves broadening with increasing $m$) and the Gaussian function $\exp(-\pi^{2}x^{2})$ (dashed curve).}
  \label{fig_F2-exp-compare}
\end{figure}

The function $F_{2}(x)$ belongs to the family of functions
\begin{equation}
F_{m}(x)=\left\{
\begin{array}{ll}
\displaystyle \cos^{m}\left(\pi x\sqrt{\frac{2}{m}}\right),&
\displaystyle\text{for } |x| \le \sqrt{\frac{m}{8}},\\
0,&
\displaystyle\text{for } |x| > \sqrt{\frac{m}{8}},
\end{array}
\right. 
\label{F}
\end{equation}
which converges to the Gaussian function $\exp(-\pi^{2}x^{2})$ as
$m\to\infty$~\cite{Romanenko2006}. This property motivates our
choice~\eqref{VV} for the time dependence of the Rabi frequencies: on
the one hand, using Gaussian-like envelopes is standard practice in
modeling atom--light
interactions~\cite{Allen12,Shore11,Bergmann98,Vitanov17}, and $F_2(x)$
closely approximates a Gaussian; on the other hand, $F_2(x)$ has
strictly finite support in time, which eliminates the need for
artificial truncation in numerical
calculations. Figure~\ref{fig_F2-exp-compare} illustrates how rapidly
the functions $F_m(x)$ approach the Gaussian function
$\exp(-\pi^{2}x^{2})$ as $m$ increases.

\section{Adiabatic Elimination of the Excited State}
\label{sec:adiabatic}

In what follows, we consider transitions between atomic momentum
states that preserve the ground internal state. We assume that the
single-photon detunings are sufficiently large, so that the excited
state remains virtually unpopulated. Effective coupling between the
momentum states is provided by the light-pulse pairs 1--3 and 2--4,
whereas the contributions of other pulse combinations are neglected
because they are far off resonance. Such coupling can drive Bragg
transitions of various orders.

For large single-photon detunings, Eqs.~\eqref{b} contain rapidly
oscillating factors, which require a small time step for numerical
integration. Adiabatic elimination of the excited state removes these
rapid oscillations and yields effective equations for the amplitudes
of the ground-state momentum components, substantially reducing
computational costs.

The condition that the detunings $\delta_{1}, \delta_{3}$ and
$\delta_{2}, \delta_{4}$ are pairwise close takes the form
\begin{align}
  \label{eq:delta_crit_diff}
&|\delta_{1}-\delta_{3}|\ll|\Delta_{13}|,\quad
|\delta_{2}-\delta_{4}|\ll|\Delta_{24}|,\nonumber\\
&|\delta_{1}-\delta_{2}|\sim|\Delta_{13}|,|\Delta_{24}|,
\end{align}
where $\Delta_{13}$ is close to $\delta_{1}$ and $\delta_{3}$, while
$\Delta_{24}$ is close to $\delta_{2}$ and $\delta_{4}$. Varying
$\Delta_{13}$ and $\Delta_{24}$ within ranges on the order of
$|\delta_{1}-\delta_{3}|$ and $|\delta_{2}-\delta_{4}|$, respectively,
does not affect the accuracy of the calculations.

It follows from Eqs.~\eqref{b} that the excited-state amplitudes
$b_{e,n}$ oscillate at frequencies close to $\Delta_{13}$ and
$\Delta_{24}$. We therefore seek $b_{e,n}$ in the form
\begin{equation}
  \label{eq:ben}
  b_{e,n}={b}^{(13)}_{e,n}e^{-i\Delta_{13}t}+{b}^{(24)}_{e,n}e^{-i\Delta_{24}t},
\end{equation}
where the amplitudes $b^{(13)}_{e,n}$ and $b^{(24)}_{e,n}$ are slowly varying functions of time.

The equations for the ground-state amplitudes $b_{g,n}$ contain both a
slowly varying component and components oscillating at frequencies
$2\Delta_{13}$ and $2\Delta_{24}$. Henceforth, in accordance with the
rotating-wave approximation~\cite{Shore1990}, we neglect the terms
oscillating at these frequencies, as well as terms oscillating at
frequencies $|\Delta_{13}\pm\Delta_{24}|$. This approximation reduces
the number of independent parameters in the problem.

As a result, Eqs.~\eqref{b} take the form
\begin{subequations}
  \label{b_ad}
  \begin{align}
     i\frac{\partial }{\partial t} b_{g,n}
    &=\delta_{\mathrm{rec}}n^{2}b_{g,n}+
        \frac{1}{2}\Omega_{1}{b}^{(13)}_{e,n+1}e^{i\tilde{\delta}_{1}t+i\varphi_{1}}
    +\frac{1}{2}\Omega_{2}{b}^{(24)}_{e,n+1}e^{i\tilde{\delta}_{2}t+i\varphi_{2}}
    +\frac{1}{2}\Omega_{3}{b}^{(13)}_{e,n-1}e^{i\tilde{\delta}_{3}t+i\varphi_{3}}
       +\mbox{}\nonumber\\
    &+\frac{1}{2}\Omega_{4}{b}^{(24)}_{e,n-1}e^{i\tilde{\delta}_{4}t+i\varphi_{4}},  \label{bg_ad}\\
    i\frac{\partial }{\partial t} {b}^{(13)}_{e,n}
    &=\delta_{\mathrm{rec}}n^{2}{b}^{(13)}_{e,n}-
        \left(\Delta_{13}+
        i\frac{\gamma}{2}
        \right){b}^{(13)}_{e,n}
    + \frac{1}{2}\Omega_{1}^{*}b_{g,n-1}e^{-i\tilde{\delta}_{1}t-i\varphi_{1}}
    + \frac{1}{2}\Omega_{3}^{*}b_{g,n+1}e^{-i\tilde{\delta}_{3}t-i\varphi_{3}}\,,
       \label{be13_ad}\\
          i\frac{\partial }{\partial t} {b}^{(24)}_{e,n}
    &=\delta_{\mathrm{rec}}n^{2}{b}^{(24)}_{e,n}-
        \left(\Delta_{24}+
        i\frac{\gamma}{2}
        \right){b}^{(24)}_{e,n}
      + \frac{1}{2}\Omega_{2}^{*}b_{g,n-1}e^{-i\tilde{\delta}_{2}t-i\varphi_{2}}
      + \frac{1}{2}\Omega_{4}^{*}b_{g,n+1}e^{-i\tilde{\delta}_{4}t-i\varphi_{4}}\,.
                                         \label{be24_ad}
\end{align}
\end{subequations}
Here we have introduced the detuning parameters
$\tilde{\delta}_{1}=\delta_{1}-\Delta_{13}$,
$\tilde{\delta}_{3}=\delta_{3}-\Delta_{13}$,
$\tilde{\delta}_{2}=\delta_{2}-\Delta_{24}$, and
$\tilde{\delta}_{4}=\delta_{4}-\Delta_{24}$.

The time derivatives $\frac{\partial}{\partial t} b^{(13)}_{e,n}$ and
$\frac{\partial}{\partial t} b^{(24)}_{e,n}$ are small compared to
$\Delta_{13} b^{(13)}_{e,n}$ and $\Delta_{24} b^{(24)}_{e,n}$,
respectively, and are therefore neglected in what follows. Moreover,
for large detunings of the light-pulse carrier frequencies from the
atomic transition frequency, the spontaneous emission rate is also
small compared to $\Delta_{13}$ and $\Delta_{24}$, and we neglect it
as well. The criterion for spontaneous emission to have a negligible
effect on the time evolution of the wave function is
\begin{equation}
\label{eq:crit}
\gamma\tau\max\!\left(|b^{(13)}_{e,n}|^{2}\right)\ll1,\quad
\gamma\tau\max\!\left(|b^{(24)}_{e,n}|^{2}\right)\ll1.
\end{equation}

For consistency with the above approximations, the recoil terms
$\delta_{\mathrm{rec}}n^{2}b^{(13)}_{e,n}$ and
$\delta_{\mathrm{rec}}n^{2}b^{(24)}_{e,n}$ in Eqs.~\eqref{be13_ad}
and~\eqref{be24_ad} should also be neglected. Consequently,
Eqs.~\eqref{be13_ad} and~\eqref{be24_ad} yield
\begin{align}
  {b}^{(13)}_{e,n}&= \frac{\Omega_{1}^{*}}{2\Delta_{13}}b_{g,n-1}e^{-i\tilde{\delta}_{1}t-i\varphi_{1}}
       +\frac{\Omega_{3}^{*}}{2\Delta_{13}}b_{g,n+1}e^{-i\tilde{\delta}_{3}t-i\varphi_{3}},\label{eq:excited13}\\
  {b}^{(24)}_{e,n}&= \frac{\Omega_{2}^{*}}{2\Delta_{24}}b_{g,n-1}e^{-i\tilde{\delta}_{2}t-i\varphi_{2}}
                      + \frac{\Omega_{4}^{*}}{2\Delta_{24}}b_{g,n+1}e^{-i\tilde{\delta}_{4}t-i\varphi_{4}} .
                      \label{eq:excited24}
\end{align}

Since the phases of the complex Rabi frequencies can be absorbed into
the phases of the electric field, we henceforth assume the Rabi
frequencies to be real without loss of generality.

Substituting Eqs.~\eqref{eq:excited13} and~\eqref{eq:excited24} into
Eq.~\eqref{bg_ad} gives the equations for the probability amplitudes
of the ground state with different momenta:
\begin{align}
  i\frac{\partial }{\partial t} b_{g,n}
  &=
      \left(
      \delta_{\mathrm{rec}}n^{2}+
      \frac{\Omega_{1}^{2}}{4\Delta_{13}}+\frac{\Omega_{2}^{2}}{4\Delta_{24}}
    +\frac{\Omega_{3}^{2}}{4\Delta_{13}}+\frac{\Omega_{4}^{2}}{4\Delta_{24}} \right)b_{g,n}+
    \left(\frac{\Omega_{1}\Omega_{3}}{4\Delta_{13}}e^{i\varPhi_{13}}
            +\frac{\Omega_{2}\Omega_{4}}{4\Delta_{24}}e^{i\varPhi_{24}}\right)b_{g,n+2} +\mbox{}\nonumber\\
  &+\left(\frac{\Omega_{1}\Omega_{3}}{4\Delta_{13}}e^{-i\varPhi_{13}}
        +\frac{\Omega_{2}\Omega_{4}}{4\Delta_{24}}e^{-i\varPhi_{24}}\right)b_{g,n-2},
     \label{eq:ad}
\end{align}
where
\begin{align}
  \varPhi_{13}&= (\tilde{\delta}_{1}-\tilde{\delta}_{3})t
                  +\varphi_{1}-\varphi_{3},\nonumber\\
  \varPhi_{24}&= (\tilde{\delta}_{2}-\tilde{\delta}_{4})t
                  +\varphi_{2}-\varphi_{4}.
                  \label{eq:adphi}  
\end{align}

We introduce the parameters
\begin{align}
   R_{1}&=\frac{\Omega_{1}^{2}}{2\Delta_{13}},\quad R_{2}=\frac{\Omega_{2}^{2}}{2\Delta_{24}},\nonumber\\
   R_{3}&=\frac{\Omega_{3}^{2}}{2\Delta_{13}},\quad R_{4}=\frac{\Omega_{4}^{2}}{2\Delta_{24}},
      \label{eq:two-photon}
\end{align}
and transform Eqs.~\eqref{eq:ad} to the variables
\begin{equation}
  \label{eq:B}
  B_{n}=b_{g,n}e^{\frac{1}{2}in\delta_{0}t+\frac{1}{2}in\varPhi},
\end{equation}
where
\begin{equation}
  \label{eq:delta0}
  \delta_{0}=\frac{1}{2}
\left(
  \tilde{\delta}_{1}-\tilde{\delta}_{3}+\tilde{\delta}_{2}-\tilde{\delta}_{4}
\right)
\end{equation}
is the mean two-photon detuning, and
\begin{equation}
  \label{eq:Phi}
 \varPhi=\frac{1}{2}
\left(
  \varphi_{1}-\varphi_{3}+\varphi_{2}-\varphi_{4}
\right) .
\end{equation}
The quantities $R_{1}$, $R_{2}$, $R_{3}$, and $R_{4}$ can be either
positive or negative depending on the signs of $\Delta_{13}$ and
$\Delta_{24}$, whereas the products $R_{1}R_{3}$ and $R_{2}R_{4}$ are
always positive.

Taking Eq.~\eqref{eq:B} into account, Eqs.~\eqref{eq:ad} become
\begin{align}
  \frac{\partial }{\partial t} B_{n}
  &=
      -i\left(
    \delta_{\mathrm{rec}}n^{2}-\frac{1}{2}n\delta_{0}+
    \frac{R_{1}}{2}+\frac{R_{2}}{2}
      +\frac{R_{3}}{2}+\frac{R_{4}}{2} \right)B_{n}-\mbox{}\nonumber\\
  &-i\left(\mathop{\mathrm{sign}}(\Delta_{13})\frac{\sqrt{R_{1}R_{3}}}{2}e^{-\frac{1}{2}i\delta t-\frac{1}{2}i\varphi}+
          \mathop{\mathrm{sign}}(\Delta_{24})\frac{\sqrt{R_{2}R_{4}}}{2}e^{\frac{1}{2}i\delta t+\frac{1}{2}i\varphi}\right)
     B_{n+2} -\mbox{}\nonumber\\
  &-i\left(\mathop{\mathrm{sign}}(\Delta_{13})\frac{\sqrt{R_{1}R_{3}}}{2}e^{\frac{1}{2}i\delta t+\frac{1}{2}i\varphi}+
    \mathop{\mathrm{sign}}(\Delta_{24})\frac{\sqrt{R_{2}R_{4}}}{2}e^{-\frac{1}{2}i\delta t-\frac{1}{2}i\varphi}\right)B_{n-2} ,
    \label{eq:adB}
\end{align}
where we have defined the difference between the two-photon detunings
of pulse pairs 2--4 and 1--3,
\begin{equation}
  \label{eq:delta}
  \delta = \tilde{\delta}_{2} - \tilde{\delta}_{4} - \tilde{\delta}_{1} + \tilde{\delta}_{3}
\end{equation}
and the difference between the phase differences for pulse pairs 2--4 and 1--3,
\begin{equation}
  \label{eq:varphi}
  \varphi = \varphi_{2} - \varphi_{4} - \varphi_{1} + \varphi_{3}.
\end{equation}
It follows from Eqs.~\eqref{eq:adB} that $\sqrt{R_{1}R_{3}}$ and
$\sqrt{R_{2}R_{4}}$ are two-photon Rabi frequencies coupling atomic
states whose momenta differ by $2\hbar k$.

\section{Calculation of the Eigenvalues of the Floquet Hamiltonian}
\label{sec:eigen}

The coefficients of Eq.~\eqref{eq:adB} are periodic functions of time
with period $T=4\pi/|\delta|$. This allows us to apply the Floquet
formalism and reduce the problem to finding the eigenvalues of the
Floquet matrix in the extended space $(n,m)$.

We seek a solution to Eq.~\eqref{eq:adB} in the form
\begin{equation}
  \label{eq:Fourier}
  B_{n}=e^{-i\varepsilon t}\sum\limits_{m=-\infty}^{{\infty}}u_{n,m}e^{-im\delta t/2}.
\end{equation}
This yields an algebraic eigenvalue problem in the extended space $(n,m)$:
\begin{align}
  \varepsilon u_{n,m}&=
                      \left(
                        \delta_{\mathrm{rec}}n^{2}-\frac{1}{2}n\delta_{0}-\frac{1}{2}m\delta+
                        \frac{R_{1}}{2}+\frac{R_{2}}{2}
      +\frac{R_{3}}{2}+\frac{R_{4}}{2} \right)u_{n,m}+\mbox{}\nonumber\\
  &+\mathop{\mathrm{sign}}(\Delta_{13})\frac{\sqrt{R_{1}R_{3}}}{2}e^{-\frac{1}{2}i\varphi}u_{n+2,m-1}+
                     \mathop{\mathrm{sign}}(\Delta_{24})\frac{\sqrt{R_{2}R_{4}}}{2}e^{\frac{1}{2}i\varphi}u_{n+2,m+1}
     +\mbox{}\nonumber\\
  &+\mathop{\mathrm{sign}}(\Delta_{13})\frac{\sqrt{R_{1}R_{3}}}{2}e^{\frac{1}{2}i\varphi}u_{n-2,m+1}+   
    \mathop{\mathrm{sign}}(\Delta_{24})\frac{\sqrt{R_{2}R_{4}}}{2}e^{-\frac{1}{2}i\varphi}u_{n-2,m-1} .
     \label{eq:Fourier-equation}
\end{align}
Treating $u_{n,m}$ as the components of a vector $\mathbf{u}$ and
replacing the double-index labeling with a single index, we can write
Eq.~\eqref{eq:Fourier-equation} in matrix form:
\begin{equation}
  \label{eq:Fourier-matrix-equation}
  \varepsilon\mathbf{u}=A\mathbf{u},
\end{equation}
where the Floquet matrix $A$ is defined by Eq.~\eqref{eq:Fourier-equation}.

Since Eq.~\eqref{eq:Fourier-equation} couples only coefficients
$u_{n,m}$ with the same parity of the index $n$, the Hilbert space
separates into two independent subspaces corresponding to even or odd
atomic momenta in units of $\hbar k$. In what follows, we restrict our
consideration to even momenta (an analogous treatment applies to odd
momenta), thereby halving the effective dimension of the Floquet
matrices.

By solving Eq.~\eqref{eq:Fourier-matrix-equation}, we obtain the
quasienergies $\varepsilon$, whose evolution as the atom--field
interaction parameters vary will be used to interpret the numerical
results.

\section{Resonant Interaction of a Two-Level Atom with a Light-Pulse Field}
\label{sec:two-level}

Suppose the atom interacts with only a single light pulse [the first
term in Eq.~\eqref{E}]. In this case, the light field couples two
atomic states—the ground and excited states—whose momenta differ by
$\hbar k$. We assume that the atomic momentum in the ground state is
zero; after transitioning to the excited state, the atomic momentum
becomes $\hbar k$. Under these conditions, Eqs.~\eqref{b}, which
govern the time evolution of the atomic state, take the form
\begin{subequations}
  \label{btwo}
  \begin{align}
     i\frac{\partial }{\partial t} b_{g,0}
    &= \frac{1}{2}\Omega_{1}b_{e,1}e^{i\delta_{1}t+i\varphi_{1}},  \label{btwog}\\
    i\frac{\partial }{\partial t} b_{e,1}
    &=\frac{1}{2}\Omega_{1}^{*}b_{g,0}e^{-i\delta_{1}t-i\varphi_{1}}+\delta_{\mathrm{rec}}b_{e,1}-i\frac{\gamma}{2}b_{e,1}.
                                         \label{btwoe}
\end{align}
\end{subequations}
Hereafter in this section, we set
$\omega_{1}=\omega_{0}+\delta_{\mathrm{rec}}$ and restrict our
consideration to short light pulses of duration $\tau\ll\gamma^{-1}$,
so that the last term in Eq.~\eqref{btwoe} can be neglected.

We introduce $b_{g}=b_{g,0}$ and $b_{e}=b_{e,1}e^{i\delta_{\mathrm{rec}}t}$. Equations~\eqref{btwo} then become
\begin{subequations}
  \label{btwom}
  \begin{align}
     i\frac{\partial }{\partial t} b_{g}
    &= \frac{1}{2}\Omega_{1}b_{e}e^{i\varphi_{1}},  \label{btwogm}\\
    i\frac{\partial }{\partial t} b_{e}
    &=\frac{1}{2}\Omega_{1}b_{g}e^{-i\varphi_{1}}.
                                         \label{btwoem}
\end{align}
\end{subequations}
In what follows, we treat $\Omega_{1}$ as a real quantity, since any
phase it might carry can be absorbed into the initial field phase
$\varphi_{1}$.

Defining
\begin{equation}
  \label{eq:vartheta}
  \vartheta(t)=\int\limits_{t_{i}}^{t}\Omega_{1}(t')\,dt',
\end{equation}
where $t_{i}$ is the onset time of the atom--field interaction, we
transform Eqs.~\eqref{btwom} into a system of equations with constant
coefficients:
\begin{subequations}
  \label{btwot}
  \begin{align}
     \frac{\partial }{\partial \vartheta} b_{g}
    &= -\frac{i}{2}b_{e}e^{i\varphi_{1}},  \label{btwogt}\\
   \frac{\partial }{\partial \vartheta} b_{e}
    &=-\frac{i}{2}b_{g}e^{-i\varphi_{1}}.
                                         \label{btwoet}
\end{align}
\end{subequations}
The solution to Eqs.~\eqref{btwot} is given by
\begin{subequations}
  \label{btwots}
  \begin{align}
      b_{g} &=\cos\frac{\vartheta}{2}\,b_{g}(t_{i})-ie^{i\varphi_{1}}\sin\frac{\vartheta}{2}\,b_{e}(t_{i}),  \label{btwogts}\\
    b_{e}
    &= \cos\frac{\vartheta}{2}\,b_{e}(t_{i})-ie^{-i\varphi_{1}}\sin\frac{\vartheta}{2}\,b_{g}(t_{i}).
                                         \label{btwoets}
\end{align}
\end{subequations}
It follows that at the end of the light pulse ($t=t_{f}$), the
populations $n_{g}=|b_{g}(t_{f})|^{2}$ and $n_{e}=|b_{e}(t_{f})|^{2}$
of the ground and excited states are
\begin{subequations}
  \label{nge}
  \begin{align}
    n_{g} &=\frac{1}{2}n_{gi}(1+\cos\theta)+\frac{1}{2}n_{ei}(1-\cos\theta)+\nonumber\\
    &+\sqrt{n_{gi}n_{ei}}\sin(\varphi_{1}+\varphi_{e}-\varphi_{g})\sin{\theta},  \label{ng}\\
    n_{e} &= \frac{1}{2}n_{gi}(1-\cos\theta)+\frac{1}{2}n_{ei}(1+\cos\theta)-\nonumber\\
    &-\sqrt{n_{gi}n_{ei}}\sin(\varphi_{1}+\varphi_{e}-\varphi_{g})\sin{\theta},
                                         \label{ne}
\end{align}
\end{subequations}
where $\theta=\vartheta(t_{f})$ is the pulse area, and
$n_{gi}=|b_{g}(t_{i})|^{2}$ and $n_{ei}=|b_{e}(t_{i})|^{2}$ are the
ground- and excited-state populations prior to the atom--field
interaction. The phases $\varphi_{g}$ and $\varphi_{e}$ of the ground-
and excited-state probability amplitudes are defined via
\begin{equation}
  \label{eq:phige}
  b_{g}(t_{i})=\sqrt{n_{gi}}e^{i\varphi_{g}},\quad b_{e}(t_{i})=\sqrt{n_{ei}}e^{i\varphi_{e}}.
\end{equation}

Equations~\eqref{nge} show that the ground- and excited-state
populations oscillate as the phase difference between the initial
probability amplitudes varies. This is a manifestation of
probability-amplitude interference arising from the superposition of
two solutions of the Schr\"odinger equation—one starting in the ground
state and the other in the excited state. The maximum amplitude of the
interference fringes is achieved at $n_{gi}=n_{ei}=\frac{1}{2}$ and a
pulse area of $\theta=\pi/2$. In this case, after the atom--field
interaction ends, we obtain
\begin{subequations}
  \label{ngepi2}
  \begin{align}
    n_{g} &= \frac{1}{2}
              \left[
              1+  \sin(\varphi_{1}+\varphi_{e}-\varphi_{g})            
              \right],  \label{ngpi2}\\
    n_{e} &=\frac{1}{2}
              \left[
              1- \sin(\varphi_{1}+\varphi_{e}-\varphi_{g})            
              \right],  \label{nepi2}
\end{align}
\end{subequations}
and, depending on the phases of the ground and excited states as well
as the field phase, $n_{g}$ and $n_{e}$ vary between $0$ and $1$,
while their population difference
\begin{equation}
  \label{eq:ng-ne}
  n_{g} - n_{e}= \sin(\varphi_{1}+\varphi_{e}-\varphi_{g})
\end{equation}
varies from $-1$ to $1$. For $\theta=\pi$, population inversion occurs
after the pulse ends ($n_{g}=n_{ei}$, $n_{e}=n_{gi}$), independent of
both the field phase and the initial phases of the ground- and
excited-state probability amplitudes.

Note that if only one of the atomic states—either ground or excited—is
populated at the onset of the interaction, then according to
Eqs.~\eqref{nge}, the post-pulse populations are completely determined
by the pulse area. Under controlled variation of the initial phase
$\varphi_{1}$ of the light-pulse electric field, Eqs.~\eqref{nge}, and
in particular their special case~\eqref{eq:ng-ne}, can serve as the
physical basis for determining the phase difference
$\varphi_{g}-\varphi_{e}$ between the ground- and excited-state
probability amplitudes prior to the atom--field interaction.

Such a dependence of quantum-state populations on the relative phase
of a coherent superposition and an external field is well known in
quantum optics; in particular, it underlies the operation of a Ramsey
interferometer~\cite{Ramsey1950}.

\section{Results and Discussion}
\label{sec:results}

In this section, we compare the interference of the momentum
components of a two-component atomic wave packet interacting with the
field of one and two pairs of counter-propagating light pulses. In the
second case, we assume that the two-photon detunings of the two pulse
pairs are different.

\subsection{Bragg Transitions Driven by Two Counter-Propagating Light Pulses}
\label{sec:bragg-two}

We first derive the condition for an $n$-photon Bragg resonance ($n$
even) under which an atom initially in a state with momentum
$n_{i}\hbar k$ transitions to a state with momentum $n_{f}\hbar k$
($n_{f}=n_{i}+n$, where $n_{i}$ and $n_{f}$ are integers) under the
action of two counter-propagating light pulses. For definiteness, we
assume that only light pulses 1 and 3 act on the atom. After each
two-photon transition involving the absorption of a photon from pulse
1 and stimulated emission into pulse 3, the atomic kinetic energy
changes by
$\hbar(\omega_{1}-\omega_{3})=\hbar(\tilde{\delta}_{1}-\tilde{\delta}_{3})$. For
an $n$-photon transition, energy conservation requires
\begin{equation}
  \label{eq:Bragg-2n}
  \hbar\frac{n}{2}(\tilde{\delta}_{1}-\tilde{\delta}_{3})=\hbar\delta_{\mathrm{rec}}(n_{f}^{2}-n_{i}^{2}),
\end{equation}
which yields the resonance condition
\begin{equation}
  \label{eq:Bragg-2n-cond}
  \tilde{\delta}_{1}-\tilde{\delta}_{3}=2\delta_{\mathrm{rec}}(n_{f}+n_{i}).
\end{equation}
The sign of $n_{i}$ determines the initial direction of motion of the
atom: positive values of $n_{i}$ correspond to motion in the positive
$z$ direction, while negative values correspond to motion in the
negative $z$ direction. Similarly, the sign of $n_{f}$ determines the
direction of motion after the transition. For example, starting from a
zero-momentum state, the two-photon, four-photon, six-photon, and
eight-photon resonances occur at
$\tilde{\delta}_{1}-\tilde{\delta}_{3}=4\delta_{\mathrm{rec}},
8\delta_{\mathrm{rec}}, 12\delta_{\mathrm{rec}}$, and
$16\delta_{\mathrm{rec}}$, respectively.

\begin{figure}[h]
  \centering
  \includegraphics[width=0.45\textwidth]{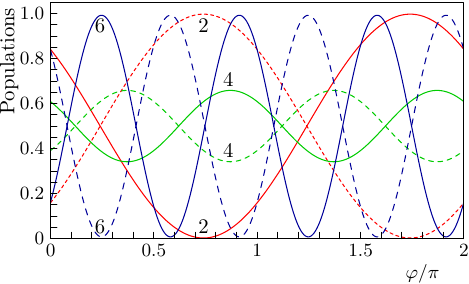}
  \caption{Populations of the zero-momentum state (dashed curve) and
    the states with momenta $2\hbar k$, $4\hbar k$, and $6\hbar k$
    (solid curves) as functions of the phase difference
    $\varphi=\varphi_{1}-\varphi_{3}$ between the counter-propagating
    light pulses. The curves for the two-photon, four-photon, and
    six-photon transitions are labeled 2, 4, and 6, respectively. The
    peak two-photon Rabi frequencies $R_{1}$ and $R_{3}$ of the
    counter-propagating pulses are equal to
    $R_{0}=8\delta_{\mathrm{rec}}$, and the carrier-frequency
    difference $\delta_{1}-\delta_{3}$ is $4\delta_{\mathrm{rec}}$
    (two-photon transition), $8\delta_{\mathrm{rec}}$ (four-photon
    transition), and $12\delta_{\mathrm{rec}}$ (six-photon
    transition). The pulse duration is
    $\tau=10\pi/\delta_{\mathrm{rec}}$. Initially, the atom is in an
    equal-weight superposition of the momentum states $0\hbar k$ and
    $n\hbar k$ ($n=2,4,6$), with an initial phase difference between
    the wave-packet components of
    $\phi_{0\hbar k}-\phi_{n\hbar k}=0.24\pi$.}
  \label{fig_Bragg-two-phi}
\end{figure}

For two counter-propagating pulses, the equations coupling the
probability amplitudes of the ground-state momentum components take
the form
\begin{align}
  i\frac{\partial }{\partial t} b_{g,n}
  &=
      \left(\delta_{\mathrm{rec}}n^{2}+
      \frac{R_{1}}{2}
      +\frac{R_{3}}{2}\right)b_{g,n}+\mathop{\mathrm{sign}}(\Delta_{13})\frac{\sqrt{R_{1}R_{3}}}{2}
      \left( e^{i\varPhi_{13}}b_{g,n+2} +
      e^{-i\varPhi_{13}}b_{g,n-2}  \right),
     \label{eq:ad-two}
\end{align}
where
\begin{equation}
  \label{eq:ad-two-Phi}
  \varPhi_{13}= (\tilde{\delta}_{1}-\tilde{\delta}_{3})t
  +\varphi_{1}-\varphi_{3}.
\end{equation}
As seen from Eq.~\eqref{eq:ad-two}, the light-field phase enters the
equations of motion through the phase factors accompanying transitions
between states with momenta $n\hbar k$ and $(n\pm 2)\hbar k$. Hence,
each two-photon step introduces a phase
$\varphi=\varphi_{1}-\varphi_{3}$. A higher-order Bragg transition can
be viewed as a sequence of such two-photon steps, so the corresponding
phase accumulates. If the atom is initially in the zero-momentum
state, the state with momentum $n\hbar k$ acquires an effective phase
of $n\varphi/2$, since reaching it requires $n/2$ two-photon
transitions. Consequently, for a Bragg transition from the
zero-momentum state to a state with momentum $n\hbar k$ (where $n$ is
an even integer), the dependence of physical observables on the phase
$\varphi$ has a period of $4\pi/n$ (Fig.~\ref{fig_Bragg-two-phi}).

In calculating the curves shown in Fig.~\ref{fig_Bragg-two-phi}, we
used the parameters $R_{0}=8\delta_{\mathrm{rec}}$ and
$\tau=10\pi/\delta_{\mathrm{rec}}$. Under these conditions, the
effective coupling pulse area is $26.531736\pi$ for the two-photon
resonance, $12.897296\pi$ for the four-photon resonance, and
$3.555238\pi$ for the six-photon resonance (these values were
determined from the dependence of the coupled momentum-state
populations on $R_{0}$ reported in Ref.~\cite{Romanenko2026}).

Since our goal is to investigate the interference of atomic states
coupled by a Bragg transition, we reduce the number of parameters and
simplify the analysis by assuming that prior to the interaction with
the field, the atom is prepared in an equal-weight superposition of
states with momenta $0\hbar k$ and $2\hbar k$ for the two-photon
transition, $0\hbar k$ and $4\hbar k$ for the four-photon transition,
and $0\hbar k$ and $6\hbar k$ for the six-photon transition. In all
cases, the populations of the respective states are equal.

For an $n$-photon Bragg transition ($n$ even), an effective two-level
interaction scheme is realized between the atom and the
counter-propagating light pulses~\cite{Giltner1995}. Therefore, the
dependence of the populations of the states with momenta $0\hbar k$
and $n\hbar k$ on the phase difference between the counter-propagating
light pulses is described by Eqs.~\eqref{ngepi2} with the substitution
$\varphi_{1}\rightarrow n\varphi/2$, which accounts for the $n/2$
two-photon steps from the state $0\hbar k$ (phase
$\varphi_{g}\rightarrow\phi_{0\hbar k}$) to the state $n\hbar k$
(phase $\varphi_{e}\rightarrow\phi_{n\hbar k}$). Consequently, equal
populations of the states coupled by an $n$-photon transition are
achieved when
\begin{equation}
\label{eq:n0hknnhk}
\varphi=2(\phi_{0\hbar k}-\phi_{n\hbar k})/n+2\pi/n.
\end{equation}

For the parameters used in Fig.~\ref{fig_Bragg-two-phi}, this
condition is satisfied at $\varphi=0.24\pi$ for the two-photon
transition, $\varphi=0.12\pi$ for the four-photon transition, and
$\varphi=0.08\pi$ for the six-photon transition, in full agreement
with the numerical results shown in the figure.

\subsection{Bragg Transitions Driven by Two Pairs of Counter-Propagating Light Pulses}
\label{sec:bragg-four}

It was shown in Ref.~\cite{Romanenko2026} that an atom initially in a
state with a definite momentum can transition to a state with another
momentum with nearly unit probability under the action of two pairs of
counter-propagating light pulses, even when the two-photon detuning
differences of neither pair satisfy the Bragg resonance condition. A
distinctive feature of such a transition is its robustness against
variations in the atom--field interaction parameters. Thus, to realize
an $n$-photon Bragg transition, the average two-photon detuning need
not lie near the resonance frequency of the corresponding Bragg
transition. Moreover, the complex nature of the atom--field
interaction means that even choosing the carrier frequencies close to
a Bragg resonance does not by itself guarantee the realization of the
corresponding transition.

For certain values of the atom--field interaction parameters, the same
final population distribution can be obtained starting from different
initial atomic momentum states. This suggests that a superposition of
such states—i.e., a two-component atomic wave packet—should exhibit
interference phenomena after interacting with the field. By nature,
these phenomena should be analogous to the interference observed
during the resonant interaction of an atom with two
counter-propagating light pulses whose carrier-frequency difference
matches a Bragg transition (Fig.~\ref{fig_Bragg-two-phi}).

\begin{figure}[h!]
  \centering
  \includegraphics[width=0.45\textwidth]{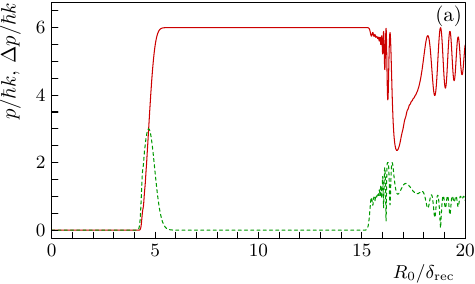}
  \vskip 5pt
  \includegraphics[width=0.45\textwidth]{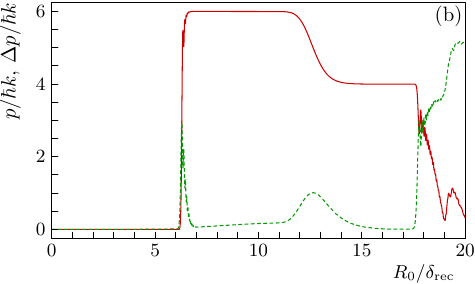}
  \vskip 5pt
  \includegraphics[width=0.45\textwidth]{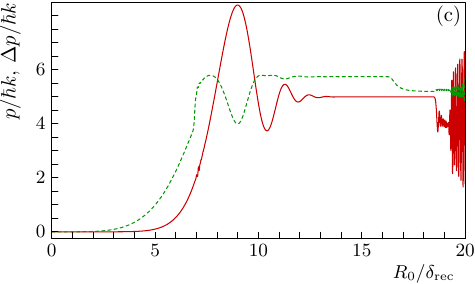}
  \caption{Mean momentum $p$ transferred to the atom (solid curve) and its
    root-mean-square deviation $\Delta p$ (dashed curve) as functions of the peak
    value $R_{0}$, assumed equal for the two-photon Rabi frequencies
    $R_{1}$, $R_{2}$, $R_{3}$, and $R_{4}$. The average two-photon
    detuning is $\delta_{0}=10\delta_{\mathrm{rec}}$, and the
    difference $\delta$ between the two-photon detunings of the pulse
    pairs is $16\delta_{\mathrm{rec}}$ (a),
    $18.5\delta_{\mathrm{rec}}$ (b), and $20\delta_{\mathrm{rec}}$
    (c). The light-pulse duration is
    $\tau=400\pi/\delta_{\mathrm{rec}}$, and the relative shifts of
    the pulse maxima are $t_{d,1}=t_{d,3}=0.175$ and
    $t_{d,2}=t_{d,4}=-0.175$. Initially, the atom is in the
    zero-momentum state; $\varphi=0$.}
  \label{fig:Bragg_four_pdp-6hk}
\end{figure}

We first consider the interaction of an atom in a definite momentum
state with the field of two pairs of counter-propagating light pulses
in regimes where, after the interaction, it transitions either into a
single momentum state or into a superposition of several momentum
states. Figure~\ref{fig:Bragg_four_pdp-6hk} shows the mean atomic
momentum $p$ and its root-mean-square deviation $\Delta p$ as
functions of the peak two-photon Rabi frequency $R_{0}$. As seen from
the figure, these dependences differ qualitatively. In all the
calculations presented, only the difference $\delta$ between the
two-photon detunings of the two pairs of counter-propagating light
pulses was varied, while all other parameters remained fixed.

Figure~\ref{fig:Bragg_four_pdp-6hk}\emph{a} demonstrates
high-efficiency momentum transfer of $6\hbar k$ to the atom over a
wide range of the two-photon Rabi frequency $R_{0}$
($\Delta p<0.001\hbar k$ for
$R_{0}\in[5.94\delta_{\mathrm{rec}},15.14\delta_{\mathrm{rec}}]$). Furthermore,
the figure shows that at $R_{0}=4.69\delta_{\mathrm{rec}}$, we have
$p=\Delta p=3\hbar k$, which corresponds to splitting the initial
zero-momentum single-component atomic wave packet into two components
with momenta $0\hbar k$ and $6\hbar k$.

In Fig.~\ref{fig:Bragg_four_pdp-6hk}\emph{b}, regions of momentum
transfer of $6\hbar k$ and $4\hbar k$ to the atom are observed as
$R_{0}$ varies, though with noticeably lower efficiency: for the
transition to $6\hbar k$, we have $\Delta p<0.1\hbar k$ for
$R_{0}\in[6.86\delta_{\mathrm{rec}},8.05\delta_{\mathrm{rec}}]$, while
for the transition to $4\hbar k$, $\Delta p<0.01\hbar k$ for
$R_{0}\in[16.4\delta_{\mathrm{rec}},17.1\delta_{\mathrm{rec}}]$. In
addition, comparing the curves for the mean momentum and its
root-mean-square deviation shows that at
$R_{0}=6.2945\delta_{\mathrm{rec}}$ the initial zero-momentum wave
packet splits into two components with momenta $0\hbar k$ and
$6\hbar k$, whereas at $R_{0}=12.646\delta_{\mathrm{rec}}$ it splits
into components with momenta $4\hbar k$ and $6\hbar k$. This
conclusion is also confirmed by analyzing the populations of the
momentum components of the resulting wave packet.

Figure~\ref{fig:Bragg_four_pdp-6hk}\emph{c} differs substantially from
Figs.~\ref{fig:Bragg_four_pdp-6hk}\emph{a}
and~\ref{fig:Bragg_four_pdp-6hk}\emph{b}. It exhibits no intervals of
$R_{0}/\delta_{\mathrm{rec}}$ where $\Delta p\ll p$, i.e., no regimes
corresponding to the transfer of a well-defined momentum to the
atom. Instead, $\Delta p>p$ over a broad range of
$R_{0}/\delta_{\mathrm{rec}}$.

The fundamental difference in the calculation parameters for this case
is that pulses 1 and 3, which interact with the atom last, satisfy the
Raman resonance condition
($\tilde{\delta}_{1}-\tilde{\delta}_{3}=\delta_{0}-\frac{1}{2}\delta=0$). Unlike
in Figs.~\ref{fig:Bragg_four_pdp-6hk}\emph{a}
and~\ref{fig:Bragg_four_pdp-6hk}\emph{b}, the resulting wave packet
here contains three rather than two momentum components. Specifically,
on the plateau near $R_{0}/\delta_{\mathrm{rec}}=15$, the states with
momenta $-4\hbar k$, $4\hbar k$, and $10\hbar k$ are populated with
probabilities close to $\frac{1}{4}$, $\frac{1}{4}$, and
$\frac{1}{2}$, respectively. On the plateau near
$R_{0}/\delta_{\mathrm{rec}}=18$, the states with momenta $-2\hbar k$,
$2\hbar k$, and $10\hbar k$ are populated with the same probabilities.

This behavior differs markedly from the interaction of a two-level
atom with two counter-propagating light pulses~\cite{Romanenko2000}
when the carrier frequency of one pulse is resonant with the atomic
transition frequency. Here, a three-component wave packet is formed,
whereas ordinary Raman interaction produces only a two-component wave
packet.

\begin{figure}[h!]
  \centering
  \includegraphics[width=0.45\textwidth]{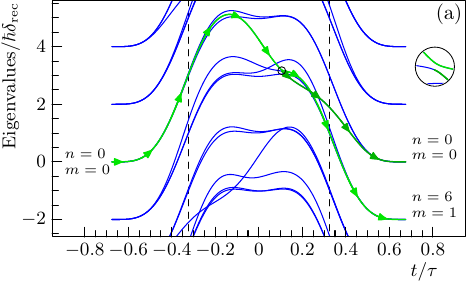}  
  \vskip 5pt
  \includegraphics[width=0.45\textwidth]{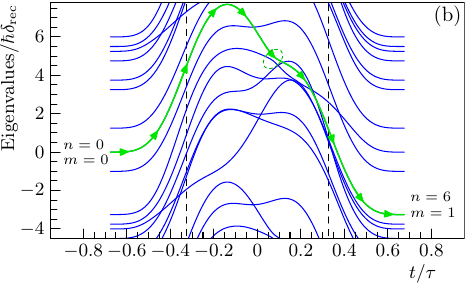}
  \vskip 5pt
  \includegraphics[width=0.45\textwidth]{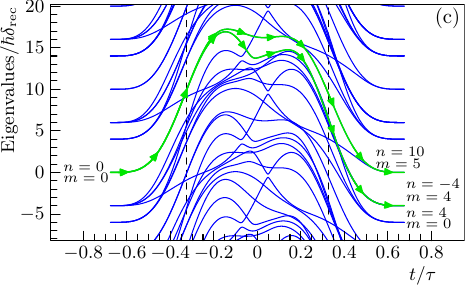}
  \caption{Time dependence of the quasienergies of atomic states (even
    $n$) in the light-pulse field. The average two-photon detuning is
    $\delta_{0}=10\delta_{\mathrm{rec}}$, and the difference between
    the two-photon detunings of the pulse pairs is
    $\delta=16\delta_{\mathrm{rec}}$ (\emph{a}),
    $18.5\delta_{\mathrm{rec}}$ (\emph{b}), and
    $20\delta_{\mathrm{rec}}$ (\emph{c}). The relative shifts of the
    pulse maxima are $t_{d,1}=t_{d,3}=0.175$ and
    $t_{d,2}=t_{d,4}=-0.175$. The peak values of the two-photon Rabi
    frequencies are $R_{0}=4.69\delta_{\mathrm{rec}}$ (\emph{a}),
    $7\delta_{\mathrm{rec}}$ (\emph{b}), and $15\delta_{\mathrm{rec}}$
    (\emph{c}). Initially, the atom is in the zero-momentum state, and
    $\varphi=0$.}
  \label{fig:Bragg-6hk-eig}
\end{figure}

These features of the atom--field interaction are governed by the
relative arrangement of the atomic quasienergy curves in the
light-pulse field. In some cases, the separation between them is
sufficiently large for the atom to remain in a single adiabatic state
throughout the entire interaction. Figure~\ref{fig:Bragg-6hk-eig}
illustrates examples of the time dependence of the quasienergies
corresponding to the atom--field interaction parameters used in
Fig.~\ref{fig:Bragg_four_pdp-6hk}. In computing the quasienergies,
even values of $n$ in the range $-20\le n\le 20$ and values of $m$ in
the range $-7\le m\le 7$ were included.

For Fig.~\ref{fig:Bragg-6hk-eig}\emph{a}, which corresponds to
Fig.~\ref{fig:Bragg_four_pdp-6hk}\emph{a} at
$R_{0}=4.69\delta_{\mathrm{rec}}$, this value of the two-photon Rabi
frequency is chosen to illustrate the case where the initial atomic
wave splits into two waves of equal amplitude. The evolution of the
atomic wave packet follows the adiabatic states indicated by the
thicker curves with arrows. Up to approximately $t=0.105\tau$, the
system evolves along one of the quasienergy curves from left to
right. Near $t=0.105\tau$, this curve undergoes an avoided crossing
with another curve (see the circle at this point and the magnified
view of the avoided-crossing region on the right of the panel). Here,
a Landau--Zener transition~\cite{Landau1932,Zener1932} between the
corresponding adiabatic states occurs with a probability close to
$\frac{1}{2}$. Such a mechanism could serve as an effective atomic
beam splitter into two equal-amplitude components were it not for the
sensitivity of the Landau--Zener transition probability to the sweep
rate along the quasienergy curve, i.e., to the light-pulse
duration. Calculations confirm that increasing the pulse duration
raises the population of the zero-momentum state while reducing that
of the $6\hbar k$ state; shortening the pulse duration produces the
opposite trend.

For the values of $\delta_{0}$ and $\delta$ used in
Fig.~\ref{fig:Bragg-6hk-eig}\emph{a}, quasienergy degeneracies
occur. For example, in the absence of the field, the zero quasienergy
corresponds not only to the state $(n=0,\;m=0)$ but also to
$(n=8,\;m=3)$, while the quasienergy $-2\delta_{\mathrm{rec}}$
corresponds to both $(n=6,\;m=1)$ and $(n=-2,\;m=2)$.

The parameters for the quasienergy curves in
Fig.~\ref{fig:Bragg-6hk-eig}\emph{b} match those of
Fig.~\ref{fig:Bragg_four_pdp-6hk}\emph{b}. This case illustrates the
transfer of momentum $6\hbar k$ to the atom in the absence of
quasienergy degeneracy in the quantum numbers $(n,m)$. The quasienergy
curve corresponding initially to the zero-momentum atomic state
(marked by the thicker line with arrows) connects to the state with
momentum $6\hbar k$ after the interaction ends. The oval highlights
the region where this curve approaches another curve corresponding to
the zero-momentum state. Increasing the two-photon detuning difference
$\delta$ by approximately 15\% compared to
Fig.~\ref{fig:Bragg-6hk-eig}\emph{a} (see the circled region) enlarges
the minimum gap between the quasienergy curves, thereby almost
completely suppressing Landau--Zener transitions between the
corresponding adiabatic states.

The parameters for the quasienergy curves in
Fig.~\ref{fig:Bragg-6hk-eig}\emph{c} correspond to those of
Fig.~\ref{fig:Bragg_four_pdp-6hk}\emph{c} at
$R_{0}=15\delta_{\mathrm{rec}}$. Under these conditions, after the
atom--field interaction, the states with momenta $-4\hbar k$ and
$4\hbar k$ are populated with equal probabilities of $\frac{1}{4}$,
and the state with momentum $10\hbar k$ with probability
$\frac{1}{2}$.  The difference $\tilde{\delta}_{1}-\tilde{\delta}_{3}$
vanishes at $\delta_{0}=10\delta_{\mathrm{rec}}$ and
$\delta=20\delta_{\mathrm{rec}}$. This means that pulses 1 and 3,
which interact with the atom last, are in Raman resonance for Bragg
transitions $n\hbar k\leftrightarrow -n\hbar k$.

At $t/\tau\approx 0.2$, the quasienergy curve corresponding to an atom
with zero initial momentum splits into two branches, one of which
leads to the state with momentum $10\hbar k$ and the other to a
superposition of states with momenta $4\hbar k$ and $-4\hbar k$. We
can explain the final atomic momentum distribution in a manner
analogous to that used in Ref.~\cite{Romanenko2025} for splitting an
atomic wave into two components.

\begin{figure}[h!]
  \centering
  \includegraphics[width=0.45\textwidth]{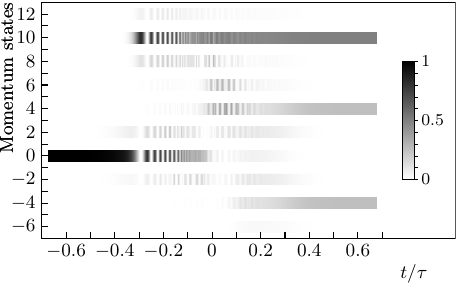}  
  \caption{Time dependence of the populations of the atomic momentum
    components during interaction with the light-pulse field. The
    average two-photon detuning is
    $\delta_{0}=10\delta_{\mathrm{rec}}$, and the difference between
    the two-photon detunings of the pulse pairs is
    $\delta=20\delta_{\mathrm{rec}}$. The relative shifts of the pulse
    maxima are $t_{d,1}=t_{d,3}=0.175$ and
    $t_{d,2}=t_{d,4}=-0.175$. The peak two-photon Rabi frequencies
    $R_{1}$, $R_{2}$, $R_{3}$, and $R_{4}$ are equal to
    $R_{0}=15\delta_{\mathrm{rec}}$, and the pulse duration is
    $\tau=400\pi/\delta_{\mathrm{rec}}$. Initially, the atom is in the
    zero-momentum state, and $\varphi=0$.}
  \label{fig_R-15-delta0-10-time}
\end{figure}

Since the zero-quasienergy level is twofold degenerate—comprising the
bare states $|n=0,m=0\rangle$ and $|n=10,m=5\rangle$, which can be
coupled in the presence of the field by a 10-photon Bragg
transition—it can also be written in terms of the degenerate
field-dressed states, which prior to the atom--field interaction take
the form
\begin{subequations}
  \begin{align}
    \label{eq:eqplus}
    |0,10,+\rangle&=\frac{|n=0,m=0\rangle+|n=10,m=5\rangle}{\sqrt{2}},\\
    |0,10,-\rangle&=\frac{|n=0,m=0\rangle-|n=10,m=5\rangle}{\sqrt{2}}.
    \label{eq:eqminus}
  \end{align}
\end{subequations}
Hence,
\begin{equation}
  \label{eq:0-0}
 |n=0,m=0\rangle=\frac{|0,10,+\rangle+|0,10,-\rangle}{\sqrt{2}},
\end{equation}
so the atomic state with zero initial momentum can be expressed as a
sum of two field-dressed eigenstates. These states are equally
populated, and as seen in Fig.~\ref{fig:Bragg-6hk-eig}\emph{c}, one of
them evolves into the state with momentum $10\hbar k$ (populated with
probability $\frac{1}{2}$), while the other evolves into a linear
superposition of the states $|n=4,m=0\rangle$ and
$|n=-4,m=4\rangle$. Consequently, the populations of the states with
momenta $4\hbar k$ and $-4\hbar k$ each equal $\frac{1}{4}$, in
agreement with the numerical calculations of the atomic momentum
distribution as well as the mean momentum and its root-mean-square
deviation. Figure~\ref{fig_R-15-delta0-10-time} shows the time
evolution of the populations of the wave-packet momentum
components. After a transient redistribution of population among many
momentum components, only the states with momenta $\pm 4\hbar k$ and
$10\hbar k$ remain significantly populated at the end of the
interaction.

\begin{figure}[h]
  \centering
  \includegraphics[width=0.45\textwidth]{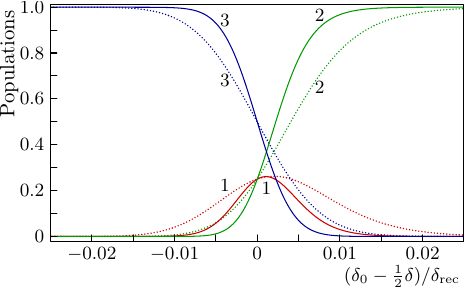}
  \caption{Populations of the atomic wave-packet components with
    momenta $4\hbar k$ (1), $-4\hbar k$ (2), and $10\hbar k$ (3) as
    functions of
    $(\delta_{0}-\frac{1}{2}\delta)/\delta_{\mathrm{rec}}$. The
    atom--field interaction parameters are
    $\delta_{0}=10\delta_{\mathrm{rec}}$, $t_{d,1}=t_{d,3}=0.175$,
    $t_{d,2}=t_{d,4}=-0.175$, $R_{0}=15\delta_{\mathrm{rec}}$, and
    $\varphi=0$. The light-pulse duration is
    $\tau=400\pi/\delta_{\mathrm{rec}}$ (solid curves) and
    $\tau=200\pi/\delta_{\mathrm{rec}}$ (dashed curves). Initially,
    the atom is in the zero-momentum state.}
  \label{fig:delta0-10-R-15-delta}
\end{figure}

Additional calculations, as expected, confirmed the robustness of this
result against variations in the light-pulse duration. As shown in
Fig.~\ref{fig:delta0-10-R-15-delta}, doubling the light-pulse duration
near $\delta_{0}-\frac{1}{2}\delta=0$ does not redistribute the
populations of the wave-packet momentum components: all curves labeled
1 and 2 intersect at a single point corresponding to populations of
$\frac{1}{4}$ for the $4\hbar k$ and $-4\hbar k$ components, while
both curves labeled 3 intersect at another point corresponding to a
population of $\frac{1}{2}$ for the $10\hbar k$ wave-packet component.

It follows from Eqs.~\eqref{eq:delta0} and~\eqref{eq:delta} that the
condition $\delta_{0}-\frac{1}{2}\delta=0$ is equivalent to the
equality of the carrier frequencies of the first and third pulses,
which interact with the atom last.  A difference between these
frequencies of only $0.02\delta_{\mathrm{rec}}$ is sufficient to steer
the initial wave packet into a single momentum state of $10\hbar k$ or
$-4\hbar k$, depending on the sign of this frequency difference,
instead of splitting it into three momentum components.

Deviating the difference $(\delta_{0}-\frac{1}{2}\delta)$ from zero
lifts the quasienergy degeneracy, which drives the transition from
wave-packet splitting to momentum deflection. To illustrate this, we
list the quasienergies near $0\delta_{\mathrm{rec}}$ and
$-4\delta_{\mathrm{rec}}$ in the absence of the field for
$\delta_{0}-\frac{1}{2}\delta=0.05\delta_{\mathrm{rec}}$ (see
Table~\ref{tab:energy_nmI}), where the atomic momentum changes by
$-4\hbar k$ after the interaction.

\begin{table}[ht]
  \caption{Zero-field quasienergies and their corresponding quantum
    numbers for
    $\delta_{0}-\frac{1}{2}\delta=0.05\delta_{\mathrm{rec}}$.}
  \centering
\begin{tabular}{|c|c|c|}
\hline
Eigenvalues  & $n$  & $m$ \\
\hline
$-4.00\delta_{\mathrm{rec}}$  &  $\hphantom{-}4$ & 0 \\
$-3.95\delta_{\mathrm{rec}}$  &  $\hphantom{-}6$ & 1 \\
$-3.80\delta_{\mathrm{rec}}$  & $-4$ & 4 \\
$-3.65\delta_{\mathrm{rec}}$  & $-6$ & 7 \\
$\hphantom{-}0.00\delta_{\mathrm{rec}}$ &  $\hphantom{-}0$ & 0 \\
$\hphantom{-}0.25\delta_{\mathrm{rec}}$  & 10 & 5 \\
\hline
\end{tabular}
\label{tab:energy_nmI}
\end{table}

From Fig.~\ref{fig:delta0-10-R-15-delta} and
Table~\ref{tab:energy_nmI}, we see that an atom initially having zero
momentum (and zero quasienergy) with quantum numbers $n=0$ and $m=0$
transitions after the interaction into the state with $n=-4$, $m=4$,
and quasienergy $-3.80\delta_{\mathrm{rec}}$.

For $\delta_{0}-\frac{1}{2}\delta=-0.05\delta_{\mathrm{rec}}$, the
zero-field quasienergies near $0\delta_{\mathrm{rec}}$ and
$-4\delta_{\mathrm{rec}}$ are given in
Table~\ref{tab:energy_nmII}. From Fig.~\ref{fig:delta0-10-R-15-delta}
and Table~\ref{tab:energy_nmII}, we see that an atom initially having
zero momentum (and zero quasienergy) with quantum numbers $n=0$ and
$m=0$ transitions after the interaction into the state with $n=10$,
$m=5$, and quasienergy $-0.25\delta_{\mathrm{rec}}$.

\begin{table}[ht]
  \caption{Zero-field quasienergies and their corresponding quantum
    numbers for
    $\delta_{0}-\frac{1}{2}\delta=-0.05\delta_{\mathrm{rec}}$.}
\centering
\begin{tabular}{|c|c|c|}
\hline
Eigenvalues  & $n$  & $m$ \\
  \hline
$-4.35\delta_{\mathrm{rec}}$  & $-6$ & 7 \\
$-4.20\delta_{\mathrm{rec}}$  &  $-4$ & 4 \\
$-4.05\delta_{\mathrm{rec}}$  &  $\hphantom{-}6$ & 1 \\
$-4.00\delta_{\mathrm{rec}}$  & $\hphantom{-}4$ & 0 \\
$-0.25\delta_{\mathrm{rec}}$ &  $10$ & 5 \\
$\hphantom{-}0.00\delta_{\mathrm{rec}}$  & 0 & 0 \\
\hline
\end{tabular}
\label{tab:energy_nmII}
\end{table}

In the case $\delta_{0}-\frac{1}{2}\delta=0$, owing to the presence of
states with identical quasienergies—specifically zero quasienergy at
$(n,m)=(0,0)$ and $(10,5)$—one expects the same atomic momentum
distribution whether the atom starts in the zero-momentum state or in
the state with momentum $10\hbar k$. Numerical calculations confirm
this expectation. Consequently, when the initial atomic state is a
superposition of states with momenta $0\hbar k$ and $10\hbar k$, the
resulting momentum distribution should be governed by the interference
of the corresponding initial components of the atomic wave packet.

\subsection{Interference of the Momentum Components of an Atomic Wave Packet}
\label{sec:interference}

\begin{figure}[h]
  \centering
  \includegraphics[width=0.45\textwidth]{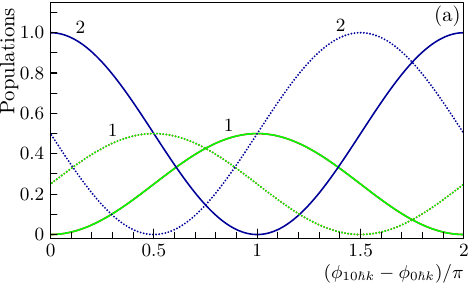}\vskip 5pt
  \includegraphics[width=0.45\textwidth]{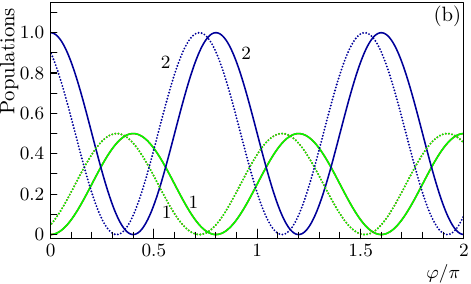}
  \caption{Populations of the atomic wave-packet components with
    momenta $4\hbar k$ and $-4\hbar k$ (1) and $10\hbar k$ (2) as
    functions of the phase difference
    $\phi_{10\hbar k}-\phi_{0\hbar k}$ between the initial components
    with momenta $10\hbar k$ and $0\hbar k$ (\emph{a}) and of the
    difference $\varphi$ between the phase differences of the
    second-and-fourth and first-and-third light-pulse pairs
    (\emph{b}), in units of $\pi$. The atom--field interaction
    parameters are $\delta_{0}=10\delta_{\mathrm{rec}}$,
    $\delta=20\delta_{\mathrm{rec}}$, $t_{d,1}=t_{d,3}=0.175$, and
    $t_{d,2}=t_{d,4}=-0.175$. The peak two-photon Rabi frequencies
    $R_{1}$, $R_{2}$, $R_{3}$, and $R_{4}$ are equal to
    $R_{0}=15\delta_{\mathrm{rec}}$, and the pulse duration is
    $\tau=400\pi/\delta_{\mathrm{rec}}$. Initially, the atom is in an
    equal-amplitude superposition of states with momenta $0\hbar k$
    and $10\hbar k$. Solid curves: $\varphi=0$ (\emph{a}),
    $\phi_{10\hbar k}-\phi_{0\hbar k}=0$ (\emph{b}). Dashed curves:
    $\varphi=0.2\pi$ (\emph{a}),
    $\phi_{10\hbar k}-\phi_{0\hbar k}=0.2\pi$ (\emph{b}).}
  \label{fig:phi-phi2}
\end{figure}

To illustrate the interference of the momentum components of an
initial atomic wave, we consider an initial state prepared as an
equal-amplitude superposition of two waves with momenta $0\hbar k$ and
$10\hbar k$. The atom--field interaction parameters are chosen to be
the same as in Fig.~\ref{fig:delta0-10-R-15-delta} at
$\delta_{0}-\frac{1}{2}\delta=0$. As seen in
Fig.~\ref{fig:phi-phi2}\emph{a}, varying the phase difference between
the initial momentum components of the wave packet produces sinusoidal
oscillations of the populations of its output momentum components with
a period of $2\pi$. Notably, varying the phases of the light
fields—and hence the parameter $\varphi$—shifts this dependence,
whereas for an initial state consisting of only a single momentum
component, varying $\varphi$ does not affect the final population
distribution. Figure~\ref{fig:phi-phi2}\emph{a} shows that at
$\varphi=\frac{1}{5}\pi$, the interference maximum shifts by
$\frac{1}{2}\pi$, i.e., the shift equals $\frac{5}{2}\varphi$.

Figure~\ref{fig:phi-phi2}\emph{b} shows that the period of the
post-interaction momentum-component populations as a function of
$\varphi$ is $\frac{4}{5}\pi$, which is twice the period $4\pi/n$ of
the populations of states coupled by an $n$-photon Bragg transition at
$n=10$. When the phase difference between the initial momentum
components with zero momentum and momentum $10\hbar k$ is changed by
$\frac{1}{5}\pi$, the dependence of the output momentum-component
populations shifts by $\frac{2}{25}\pi$ (dashed curves), i.e., a
factor of $\frac{5}{2}$ smaller than the initial phase shift between
the atomic wave-packet components. This agrees with the ratio between
the shifts of the curves shown in Fig.~\ref{fig:phi-phi2}\emph{a} when
the light-pulse phases are varied.

It follows from Fig.~\ref{fig:phi-phi2} that the phase difference
between the initial momentum components of an atomic wave packet can
be determined both from the relative populations of the resulting
atomic momentum components and, for example, from the position of a
maximum or minimum of one of these components as $\varphi$ is varied.

\begin{figure}[h!]
  \centering
  \includegraphics[width=0.45\textwidth]{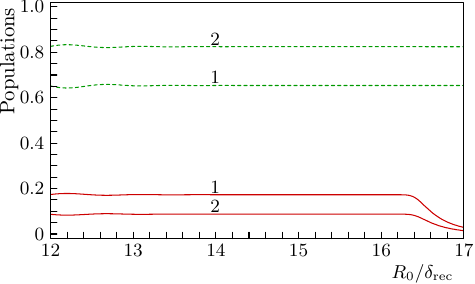}
  \caption{Populations of the $\pm 4\hbar k$ (solid curves) and
    $10\hbar k$ (dashed curves) momentum components of the atomic wave
    packet after interaction with the light-pulse field as functions
    of the peak value $R_{0}$ of the two-photon Rabi frequencies
    $R_{1}$, $R_{2}$, $R_{3}$, and $R_{4}$. The average two-photon
    detuning is $\delta_{0}=10\delta_{\mathrm{rec}}$, and the
    difference between the two-photon detunings of the pulse pairs is
    $\delta=20\delta_{\mathrm{rec}}$. The light-pulse duration is
    $\tau=400\pi/\delta_{\mathrm{rec}}$ (curves~\emph{1}) and
    $\tau=400.02\pi/\delta_{\mathrm{rec}}$ (curves~\emph{2}). The
    relative shifts of the pulse maxima are $t_{d,1}=t_{d,3}=0.175$
    and $t_{d,2}=t_{d,4}=-0.175$. Prior to the interaction, the atomic
    state is a two-component wave packet formed by momentum components
    $0\hbar k$ and $10\hbar k$ of equal amplitude with phases $0$ and
    $0.4\pi$, respectively; $\varphi=0$.}
  \label{fig:delta0-10-delta-20-tau-200-200_1-R}
\end{figure}

Figure~\ref{fig:delta0-10-delta-20-tau-200-200_1-R} illustrates the
robustness of the populations of the resulting wave-packet momentum
components against variations in the light-pulse amplitude
(cf. Fig.~\ref{fig:Bragg_four_pdp-6hk}\emph{c}). The parameters
correspond to those of Fig.~\ref{fig:phi-phi2}\emph{a} at
$\phi_{10\hbar k}-\phi_{0\hbar k}=0.4\pi$. At the same time, as seen
from the same figure (cf. curves~\emph{1} and~\emph{2}), in contrast
to amplitude variations, varying the light-pulse duration alters the
post-interaction populations of the atomic momentum components. As in
Fig.~\ref{fig:phi-phi2}, the populations of the $\pm 4\hbar k$
components remain equal.

To observe interference of atomic states, the atom--field interaction
parameters must be chosen such that the interaction of a
single-component atomic wave packet with the field splits it into a
small number of momentum components. From studies of a two-level atom
interacting with two counter-propagating light pulses of different
carrier frequencies~\cite{Romanenko2000}—when the carrier frequency of
one pulse is resonant with the atomic transition frequency—it is known
that an initial single-component atomic wave packet transforms after
the interaction into a wave packet with two momentum components. For
Bragg transitions, the analog of a single light pulse is a pair of
counter-propagating pulses whose joint action drives a two-photon
transition.  Let us consider the case where such a pair is formed by
pulses~1 and~3, which for our chosen values of $t_{d,1}$, $t_{d,2}$,
$t_{d,3}$, and $t_{d,4}$ interact with the atom last.

\subsubsection{Nondegenerate quasienergies}
\label{sec:nondeg}

\begin{figure}[p!]
  \centering
  \includegraphics[width=0.45\textwidth]{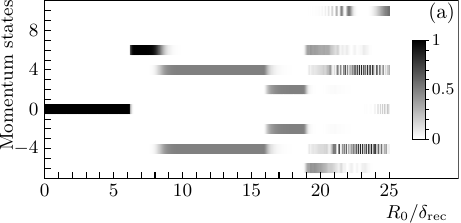}\\\vspace*{2mm}
  \includegraphics[width=0.45\textwidth]{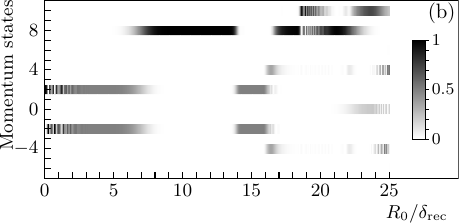}\\\vspace*{2mm}
  \includegraphics[width=0.45\textwidth]{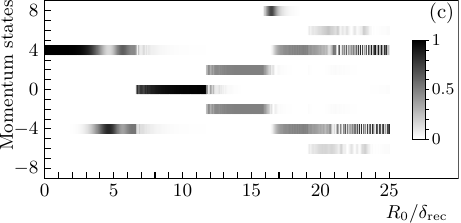}\\\vspace*{2mm}
  \includegraphics[width=0.45\textwidth]{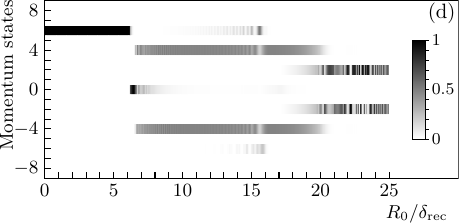}\\\vspace*{2mm}
  \includegraphics[width=0.45\textwidth]{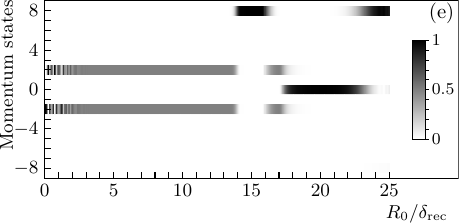}  
  \caption{Populations of the atomic momentum components after
    interaction with the light-pulse field as functions of the peak
    two-photon Rabi frequency $R_{0}$. The atom--field interaction
    parameters are $\delta_{0}=9.8\delta_{\mathrm{rec}}$,
    $\delta=2\delta_{0}=19.6\delta_{\mathrm{rec}}$,
    $t_{d,1}=t_{d,3}=0.175$, $t_{d,2}=t_{d,4}=-0.175$, $\varphi=0$,
    and $\tau=400\pi/\delta_{\mathrm{rec}}$. Initially, the atom is in
    the state with momentum $0\hbar k$ (\emph{a}), $2\hbar k$
    (\emph{b}), $4\hbar k$ (\emph{c}), $6\hbar k$ (\emph{d}), and
    $-2\hbar k$ (\emph{e}).}
  \label{fig:delta0-9_8-delta-19_6-R}
\end{figure}

We choose the carrier-frequency differences so as to avoid quasienergy
degeneracies, where atomic states with different momenta correspond to
the same eigenvalue, as occurred in the illustrative examples above
(in particular, for the states with momenta $0\hbar k$ and $10\hbar k$
corresponding to zero quasienergy; see
Figs.~\ref{fig:Bragg_four_pdp-6hk}\emph{c}--\ref{fig:Bragg-6hk-eig}\emph{c}
and~\ref{fig:phi-phi2}--\ref{fig:delta0-10-delta-20-tau-200-200_1-R}). To
determine which momentum components of the initial atomic wave packet
can interfere after interacting with the field, we consider cases
where the atom is initially in a state with momentum $n\hbar k$ ($n$
even; see Fig.~\ref{fig:delta0-9_8-delta-19_6-R}).

\begin{figure}[h]
  \centering
  \includegraphics[width=0.45\textwidth]{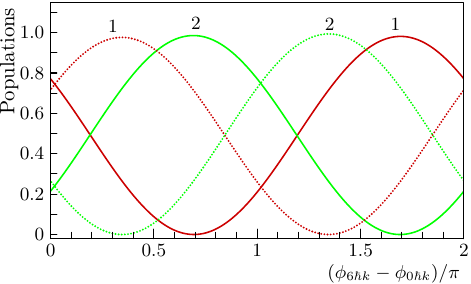}
  \caption{Final populations of the atomic wave-packet components with
    momenta $-4\hbar k$ (1) and $4\hbar k$ (2) as functions of the
    phase difference $\phi_{6\hbar k}-\phi_{0\hbar k}$ between the
    input components with momenta $6\hbar k$ and $0\hbar k$, expressed
    in units of $\pi$. The atom--field interaction parameters are
    $\delta_{0}=9.8\delta_{\mathrm{rec}}$ and
    $\delta=19.6\delta_{\mathrm{rec}}$; the relative shifts of the
    pulse maxima are $t_{d,1}=t_{d,3}=0.175$ and
    $t_{d,2}=t_{d,4}=-0.175$. The peak values of the two-photon Rabi
    frequencies $R_{1}$, $R_{2}$, $R_{3}$, and $R_{4}$ are equal to
    $R_{0}=10\delta_{\mathrm{rec}}$. The light-pulse duration is
    $\tau=400\pi/\delta_{\mathrm{rec}}$ (solid curves) and
    $\tau=800\pi/\delta_{\mathrm{rec}}$ (dashed curve). Initially, the
    atom is in an equal-amplitude superposition of states with momenta
    $0\hbar k$ and $6\hbar k$.}
  \label{fig:delta0-9_8-R-10-delta-19_6-phi2}
\end{figure}

The purpose of analyzing these dependences of the momentum-component
populations on the peak two-photon Rabi frequency $R_{0}$ is to
identify intervals of $R_{0}$ where the populations of two resulting
momentum components are approximately $\frac{1}{2}$, as well as pairs
of initial atomic momenta that yield virtually identical final
population distributions for the same values of $R_{0}$. As seen from
the figure, for an initial zero-momentum state, such a partner state
is the state with momentum $6\hbar k$ in the interval
$R_{0}\in[10\delta_{\mathrm{rec}},11\delta_{\mathrm{rec}}]$. After
interacting with the field, both initial states evolve into a
superposition of the momentum components $4\hbar k$ and $-4\hbar k$,
with the population of each exceeding $0.48$ across this interval. For
further analysis, we choose $R_{0}=10\delta_{\mathrm{rec}}$. Typical
interference dependences of the populations of the $4\hbar k$ and
$-4\hbar k$ components on the initial relative phase
$\phi_{6\hbar k}-\phi_{0\hbar k}$ are shown in
Fig.~\ref{fig:delta0-9_8-R-10-delta-19_6-phi2}. Results are presented
for two light-pulse durations and differ markedly.

\begin{figure}[h!]
  \centering
  \includegraphics[width=0.45\textwidth]{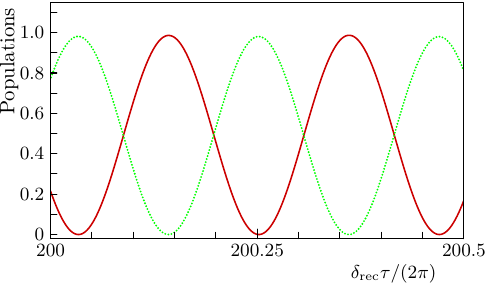}
  \caption{Final populations of the atomic wave-packet components with
    momenta $4\hbar k$ (solid curve) and $-4\hbar k$ (dashed curve) as
    functions of the light-pulse duration $\tau$. The atom--field
    interaction parameters are $\delta_{0}=9.8\delta_{\mathrm{rec}}$
    and $\delta=19.6\delta_{\mathrm{rec}}$; the relative shifts of the
    pulse maxima are $t_{d,1}=t_{d,3}=0.175$ and
    $t_{d,2}=t_{d,4}=-0.175$. The peak values of the two-photon Rabi
    frequencies $R_{1}$, $R_{2}$, $R_{3}$, and $R_{4}$ are equal to
    $R_{0}=10\delta_{\mathrm{rec}}$, and $\varphi=0$. Initially, the
    atom is in an equal-amplitude superposition of states with momenta
    $0\hbar k$ and $6\hbar k$ with equal (zero) phases.}
  \label{fig:delta0-9_8-R-10-delta-19_6-tau}
\end{figure}

Figure~\ref{fig:delta0-9_8-R-10-delta-19_6-tau} shows the populations
of the $-4\hbar k$ and $4\hbar k$ momentum components of the final
atomic state as functions of the light-pulse duration $\tau$. The
sinusoidal character of this dependence clearly has an interference
origin: the amplitude of each component is determined by a linear
superposition of contributions from the input momentum components
$0\hbar k$ and $6\hbar k$, which acquire different phases during their
evolution in the field. This phase difference can be formally
interpreted as a difference in ``optical path lengths'' proportional
to the light-pulse duration. The oscillation period with respect to
$\tau$ is $0.436\pi/\delta_{\mathrm{rec}}$.

\begin{figure}[p!]
  \centering
  \includegraphics[width=0.45\textwidth]{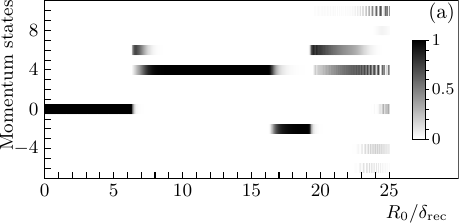}\\\vspace*{2mm}
  \includegraphics[width=0.45\textwidth]{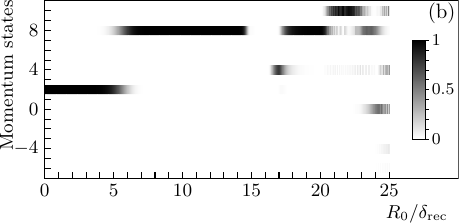}\\\vspace*{2mm}
  \includegraphics[width=0.45\textwidth]{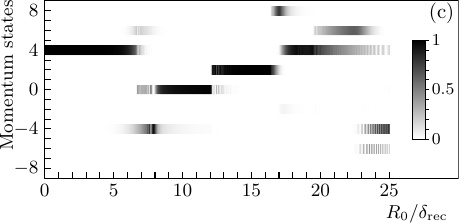}\\\vspace*{2mm}
  \includegraphics[width=0.45\textwidth]{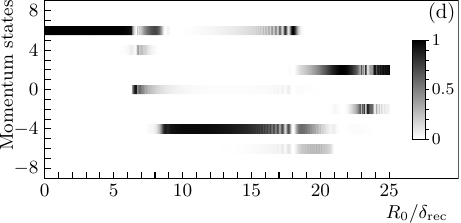}\\\vspace*{2mm}
  \includegraphics[width=0.45\textwidth]{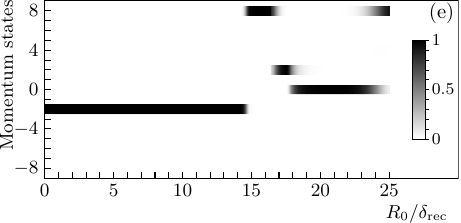}  
  \caption{Populations of the atomic momentum components in the
    light-pulse field as functions of the peak two-photon Rabi
    frequency $R_{0}$. The atom--field interaction parameters are
    $\delta_{0}=9.8\delta_{\mathrm{rec}}$,
    $\delta=20\delta_{\mathrm{rec}}$ (slightly exceeding
    $2\delta_{0}$), $t_{d,1}=t_{d,3}=0.175$, $t_{d,2}=t_{d,4}=-0.175$,
    $\varphi=0$, and $\tau=400\pi/\delta_{\mathrm{rec}}$. Initially,
    the atom is in the state with momentum $0\hbar k$ (\emph{a}),
    $2\hbar k$ (\emph{b}), $4\hbar k$ (\emph{c}), $6\hbar k$
    (\emph{d}), and $-2\hbar k$ (\emph{e}).}
  \label{fig:delta0-9_8-delta-20-R}
\end{figure}

Numerical calculations indicate that the condition
$\delta=2\delta_{0}$ is required to observe interference. Even a
slight deviation from this equality eliminates the splitting of a
single momentum component into two (see
Fig.~\ref{fig:delta0-9_8-delta-20-R}).

In choosing the parameters for the plots shown in
Figs.~\ref{fig:delta0-9_8-delta-19_6-R}--\ref{fig:delta0-9_8-delta-20-R},
we deliberately avoided quasienergy degeneracies so that the
associated features would not complicate the interpretation of the
computer simulation results. We now turn to the case where the choice
of $\delta_{0}$ (and, correspondingly, $\delta=2\delta_{0}$) leads to
quasienergy degeneracy.

\subsubsection{Degenerate quasienergies}
\label{sec:deg}

It follows from Eq.~\eqref{eq:Fourier-matrix-equation} that in the
absence of the field, the quasienergy is given by
\begin{equation}
  \label{eq:energy-zero}
  \varepsilon_{n,m}=
  \delta_{\mathrm{rec}}n^{2}-\frac{1}{2}n\delta_{0}-\frac{1}{2}m\delta.
\end{equation}
For the case of primary interest here—splitting of an atomic wave
packet—we set $\delta=2\delta_{0}$. The quasienergy
$\varepsilon_{n,m}$ then vanishes when the average two-photon detuning
$\delta_{0}$ equals
\begin{equation}
  \label{eq:delta0-zero}
  \delta_{0}=\frac{2\delta_{\mathrm{rec}}n^{2}}{n+2m}.
\end{equation}
Equation~\eqref{eq:delta0-zero} shows that there exist values of
$\delta_{0}$ for which several quasienergies with different values of
$n$ vanish simultaneously. Table~\ref{tab:energy_zero} illustrates
this behavior.

In the first six rows of the table, the values of $\delta_{0}$ are
chosen so that the quasienergy for positive even values of $n$ is zero
at $m=0$. The last row corresponds to
$\delta_{0}=10\delta_{\mathrm{rec}}$, where zero quasienergy for
$n=10$ is achieved at $m=5$, which matches
Figs.~\ref{fig:Bragg-6hk-eig}\emph{c}, \ref{fig:delta0-10-R-15-delta},
and~\ref{fig:phi-phi2}.

\begin{table}[ht]
  \caption{Values of $m$ corresponding to zero quasienergies.}
\label{tab:energy_zero}
\centering
\begin{tabular}{|c|c|c|c|c|c|c|}
\hline
$\delta_{0}/\delta_{\mathrm{rec}}$  & $n=2$  & $n=4$  & $n=6$  & $n=8$  & $n=10$  & $n=12$ \\
  \hline
$4$  & $0$ & $2$ & $6$ & $12$ &  $20$ & $30$ \\
  $8$  & --- & $0$ & --- & $4$ & --- & $12$ \\
$12$ & --- & --- & $0$ &  --- &   --- & $6$ \\
$16$ &  --- & $-1$ &  --- & $0$ &   --- & $3$ \\
$20$ &  --- &  --- &  --- &  --- &  $0$ &  --- \\
  $24$ & --- & --- & --- & --- &  --- & $0$ \\\hline
    $10$  & --- & --- & --- & --- & $5$ & --- \\
\hline
\end{tabular}
\end{table}

As seen from the first row of Table~\ref{tab:energy_zero}, at
$\delta_{0}=4\delta_{\mathrm{rec}}$, zero quasienergy is possible (for
an appropriate choice of $m$) simultaneously for all even $n$; at
$\delta_{0}=8\delta_{\mathrm{rec}}$, for $n$ divisible by 4; and at
$\delta_{0}=12\delta_{\mathrm{rec}}$, for $n$ divisible by 6. In the
next row ($\delta_{0}=16\delta_{\mathrm{rec}}$), the quasienergies can
again vanish for $n$ divisible by 4.

Let us explain this pattern. Suppose the quasienergy vanishes for a
given value $n=n_{1}$ at $m=0$. We determine the values of $n=n_{2}$
and nonzero $m$ for which it also vanishes. We have
\begin{equation}
  \label{eq:delta0-zero-two}
  \delta_{0}=2\delta_{\mathrm{rec}}n_{1}=\frac{2\delta_{\mathrm{rec}}n_{2}^{2}}{n_{2}+2m},
\end{equation}
which yields
\begin{equation}
  \label{eq:delta0-zero-m}
  m=\frac{(n_{2}-n_{1})n_{2}}{2n_{1}}.
\end{equation}
Thus, $m$ must be an integer, which holds whenever the numerator
contains all prime factors of the denominator. In particular, this is
always satisfied when $n_{2}$ is a multiple of $n_{1}$, as
demonstrated in Table~\ref{tab:energy_zero}. The fourth row of the
table shows that zero quasienergy is also possible when $n_{1}$ is a
multiple of $n_{2}$ ($n_{1}=8$, $n_{2}=4$).

\begin{figure}[h!]
  \centering
  \includegraphics[width=0.45\textwidth]{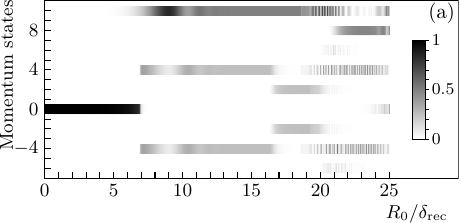}\\\vspace*{2mm}
  \includegraphics[width=0.45\textwidth]{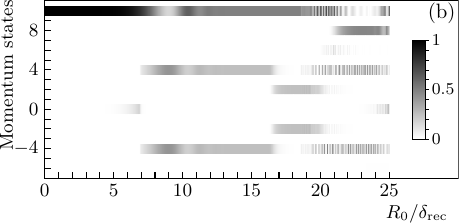}
  \caption{Populations of the atomic momentum components after
    interaction with the light-pulse field as functions of the peak
    two-photon Rabi frequency $R_{0}$. The atom--field interaction
    parameters are $\delta_{0}=10\delta_{\mathrm{rec}}$,
    $\delta=2\delta_{0}=20\delta_{\mathrm{rec}}$,
    $t_{d,1}=t_{d,3}=0.175$, $t_{d,2}=t_{d,4}=-0.175$, $\varphi=0$,
    and $\tau=400\pi/\delta_{\mathrm{rec}}$. Initially, the atom is in
    the state with momentum $0\hbar k$ (\emph{a}) or $10\hbar k$
    (\emph{b}).}
  \label{fig:delta0-10-delta-20-n10-R}
\end{figure}

The value $\delta_{0}=10\delta_{\mathrm{rec}}$ was used in the
calculations shown in Figs.~\ref{fig:Bragg-6hk-eig}\emph{c},
\ref{fig:delta0-10-R-15-delta}, and~\ref{fig:phi-phi2}. Interaction
with the field of an atom with initial momentum $0\hbar k$ or
$10\hbar k$ produces a wave packet with three momentum components:
$-4\hbar k$, $4\hbar k$, and $10\hbar k$. This is confirmed by
Fig.~\ref{fig:delta0-10-delta-20-n10-R}, which shows the populations
of the final atomic momentum components as functions of the peak
two-photon Rabi frequency $R_{0}$.

When the initial atomic state is a superposition of states with
momenta $0\hbar k$ and $10\hbar k$, the amplitude distribution among
the $-4\hbar k$, $4\hbar k$, and $10\hbar k$ components depends on the
phase difference between the input waves. These dependences are shown
in Fig.~\ref{fig:phi-phi2}, which also displays their dependence on
the difference $\varphi$ between the phase differences of the
interacting light-wave pairs.

\begin{figure}[h!]
  \centering
  \includegraphics[width=0.45\textwidth]{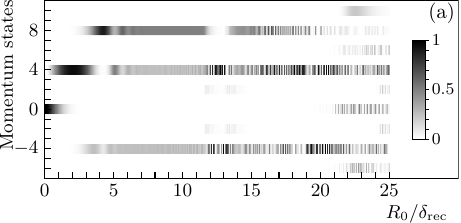}\\\vspace*{2mm}
  \includegraphics[width=0.45\textwidth]{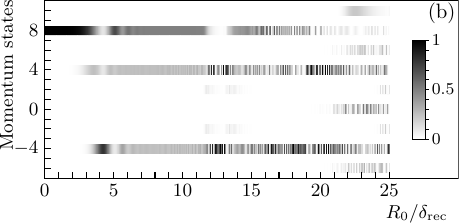}
  \caption{Populations of the atomic momentum components after
    interaction with the light pulses as functions of the peak
    two-photon Rabi frequency $R_{0}$. The atom--field interaction
    parameters are $\delta_{0}=8\delta_{\mathrm{rec}}$,
    $\delta=2\delta_{0}=16\delta_{\mathrm{rec}}$,
    $t_{d,1}=t_{d,3}=0.175$, $t_{d,2}=t_{d,4}=-0.175$, $\varphi=0$,
    and $\tau=400\pi/\delta_{\mathrm{rec}}$. Initially, the atom is in
    the state with momentum $0\hbar k$ (\emph{a}) or $8\hbar k$
    (\emph{b}).}
  \label{fig:delta0-8-delta-16-n10-R}
\end{figure}

Similar scattering of a single-component atomic wave also occurs for
the case corresponding to the second row of
Table~\ref{tab:energy_zero}. Specifically, splitting of a
single-component wave into three momentum components is observed for
atoms with initial momentum $0\hbar k$ or $8\hbar k$ (see
Fig.~\ref{fig:delta0-8-delta-16-n10-R}). The dependence of the
populations of the $-4\hbar k$, $4\hbar k$, and $8\hbar k$ momentum
components on the initial phase difference is analogous to that shown
in Fig.~\ref{fig:phi-phi2} and is therefore omitted here. As in the
case of nondegenerate quasienergies, for degenerate quasienergies the
interference outcome depends sinusoidally on the light-pulse duration.

Thus, in the presence of quasienergy degeneracy (where the same
quasienergy corresponds to atomic states with different momenta), a
single-component atomic wave can split into three components: one with
a population equal to half the initial population, and two with
populations equal to one quarter of the initial population each. If
the initial atomic state is a superposition of momentum components
with identical quasienergies, interference of the momentum components
of the final atomic state can be observed after the interaction. In
this regime, half of the total population is carried by the momentum
component coinciding with one of the initial components, while the
remaining half is divided equally between two other components having
equal magnitudes and opposite directions of momentum.

\subsubsection{Interference under half mirror reflection}
\label{sec:mirror}

In this subsection, we examine the interference of two momentum
components of an atomic wave packet having equal magnitudes and
opposite directions of momentum.

In Ref.~\cite{Romanenko2026}, specular reflection of an atom from the
light field was studied for $\delta_{0}=0$ based on the Bragg
resonance condition $n\hbar k\leftrightarrow -n\hbar k$ in the field
of two counter-propagating light waves. To investigate the
interference of the momentum components of a two-component atomic wave
packet, one must find atom--field interaction parameters for which
each component ($n\hbar k$ and $-n\hbar k$), when interacting with the
field individually, splits into two components with equal populations
and momenta $n\hbar k$ and $-n\hbar k$.

To this end, we examine the dependences of the mean atomic momentum
$p$ and its root-mean-square deviation $\Delta p$ on the two-photon
detuning difference $\delta$ for various values of $R_{0}$ under the
condition $\delta=2\delta_{0}$, separately for initial momenta
$n\hbar k$ and $-n\hbar k$. From these dependences, we identify
intervals of $\delta$ in which the mean atomic momentum after the
interaction vanishes while the root-mean-square deviation equals
$\Delta p=n\hbar k$ for both initial momenta. After selecting a value
of $\delta$ from these intervals, we calculate the dependences of the
populations of the momentum components with momenta $n\hbar k$ and
$-n\hbar k$ on the atom--field interaction parameters when the initial
atomic state is a superposition of these two momentum components.

\begin{figure}[h!]
  \centering
  \includegraphics[width=0.45\textwidth]{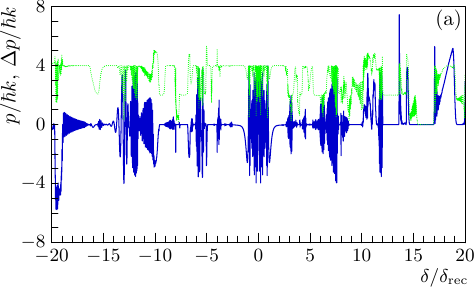}\\\vspace*{2mm}
  \includegraphics[width=0.45\textwidth]{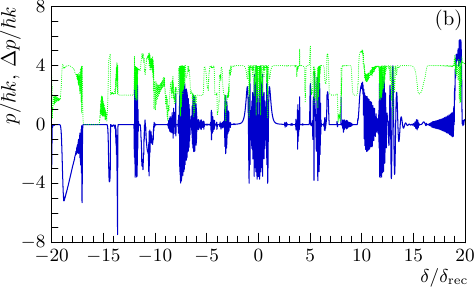}
  \caption{Mean momentum $p$ (solid curve) and root-mean-square
    momentum deviation $\Delta p$ (dashed curve) as functions of the
    two-photon detuning difference $\delta$ under the condition
    $\delta=2\delta_{0}$. The relative shifts of the light-pulse
    maxima are $t_{d,1}=t_{d,3}=0.175$ and
    $t_{d,2}=t_{d,4}=-0.175$. The peak two-photon Rabi frequency is
    $R_{0}=12\delta_{\mathrm{rec}}$, and $\varphi=0$. Initially, the
    atom is in the state with momentum $4\hbar k$ (\emph{a}) or
    $-4\hbar k$ (\emph{b}).}
  \label{fig:delta0-2delta-n4-nm4-R-12-p-dp}
\end{figure}

Figure~\ref{fig:delta0-2delta-n4-nm4-R-12-p-dp} shows the dependences
of the mean atomic momentum and the root-mean-square momentum
deviation on the two-photon detuning difference $\delta$ under the
condition $\delta=2\delta_{0}$ for initial atomic momenta
$\pm 4\hbar k$.

Comparing Figs.~\ref{fig:delta0-2delta-n4-nm4-R-12-p-dp}\emph{a}
and~\ref{fig:delta0-2delta-n4-nm4-R-12-p-dp}\emph{b}, plotted for
initial momenta $4\hbar k$ and $-4\hbar k$, respectively, we see that
the mean atomic momentum after the interaction is close to zero while
the root-mean-square momentum deviation is simultaneously close to
$4\hbar k$ around $\delta=\pm 2\delta_{\mathrm{rec}}$. For further
numerical simulations of the interference of the initial atomic
wave-packet momentum components, we choose
$\delta_{0}=1.2\delta_{\mathrm{rec}}$ and
$\delta=2.4\delta_{\mathrm{rec}}$.

\begin{figure}[h]
  \centering
  \includegraphics[width=0.45\textwidth]{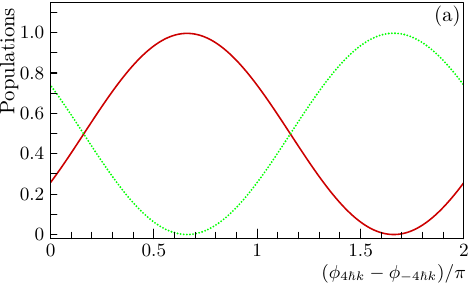}\\\vskip 5pt
  \includegraphics[width=0.45\textwidth]{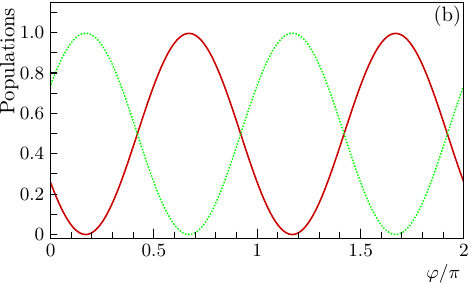}
  \caption{Final populations of the atomic wave-packet components with
    momenta $4\hbar k$ (solid curve) and $-4\hbar k$ (dashed curve) as
    functions of the phase difference
    $\phi_{4\hbar k}-\phi_{-4\hbar k}$ between the input components
    with momenta $4\hbar k$ and $-4\hbar k$ (\emph{a}) and of the
    difference $\varphi$ between the phase differences of the
    second-and-fourth and first-and-third light-pulse pairs
    (\emph{b}), in units of $\pi$. The atom--field interaction
    parameters are $\delta_{0}=1.2\delta_{\mathrm{rec}}$ and
    $\delta=2.4\delta_{\mathrm{rec}}$, with relative pulse-maximum
    shifts $t_{d,1}=t_{d,3}=0.175$ and $t_{d,2}=t_{d,4}=-0.175$. The
    peak two-photon Rabi frequency is $R_{0}=12\delta_{\mathrm{rec}}$,
    and the pulse duration is
    $\tau=400\pi/\delta_{\mathrm{rec}}$. Initially, the atom is in an
    equal-amplitude superposition of states with momenta $4\hbar k$
    and $-4\hbar k$.}
  \label{fig:phi-phi3}
\end{figure}

Figure~\ref{fig:phi-phi3} shows that the populations of the
$\pm 4\hbar k$ momentum components of the final atomic wave packet
depend sinusoidally on the phase difference between the input momentum
components with a period of $2\pi$ (\emph{a}) and on the difference
$\varphi$ between the light-wave phase differences with a period of
$\pi$ (\emph{b}).

\begin{figure}[h]
  \centering
  \includegraphics[width=0.45\textwidth]{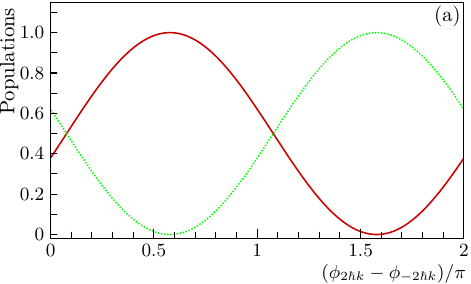}\\\vskip 5pt
  \includegraphics[width=0.45\textwidth]{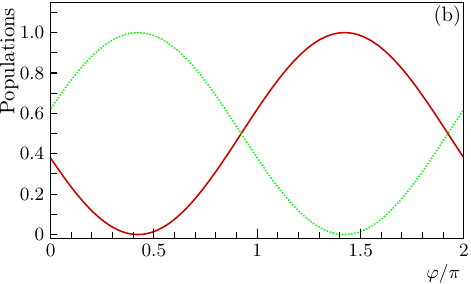}
  \caption{Final populations of the atomic wave-packet components with
    momenta $2\hbar k$ (solid curve) and $-2\hbar k$ (dashed curve) as
    functions of the phase difference
    $\phi_{2\hbar k}-\phi_{-2\hbar k}$ between the input components
    with momenta $2\hbar k$ and $-2\hbar k$ (\emph{a}) and of the
    difference $\varphi$ between the phase differences of the
    second-and-fourth and first-and-third light-pulse pairs
    (\emph{b}), in units of $\pi$. The atom--field interaction
    parameters are $\delta_{0}=9.1\delta_{\mathrm{rec}}$ and
    $\delta=18.2\delta_{\mathrm{rec}}$, with relative pulse-maximum
    shifts $t_{d,1}=t_{d,3}=0.175$ and $t_{d,2}=t_{d,4}=-0.175$. The
    peak two-photon Rabi frequencies are
    $R_{0}=12\delta_{\mathrm{rec}}$, and the pulse duration is
    $\tau=400\pi/\delta_{\mathrm{rec}}$. Initially, the atom is in an
    equal-amplitude superposition of states with momenta $2\hbar k$
    and $-2\hbar k$.}
  \label{fig:phi-phi3-2m2}
\end{figure}

From dependences analogous to those shown in
Fig.~\ref{fig:delta0-2delta-n4-nm4-R-12-p-dp}, but for initial momenta
$\pm 2\hbar k$, we find an interval of $\delta$ in which the
conditions $p\approx 0$ and $\Delta p\approx 2\hbar k$ hold
simultaneously for both initial momenta. This interval is
$[17.8\delta_{\mathrm{rec}},
18.8\delta_{\mathrm{rec}}]$. Figure~\ref{fig:phi-phi3-2m2} displays
the populations of the output components with momenta $\pm 2\hbar k$
for $\delta=18.2\delta_{\mathrm{rec}}$. As in the case of the
$\pm 4\hbar k$ components, the dependence on the initial phase
difference is sinusoidal with a period of $2\pi$, whereas the
dependence on $\varphi$ has a period of $2\pi$ (twice that for
$\pm 4\hbar k$). This is consistent with the fact that the overall
Bragg transition between the states with momenta $\pm 2\hbar k$
involves half as many two-photon steps as the transition between the
states with momenta $\pm 4\hbar k$.

\begin{figure}[h!]
  \centering
  \includegraphics[width=0.45\textwidth]{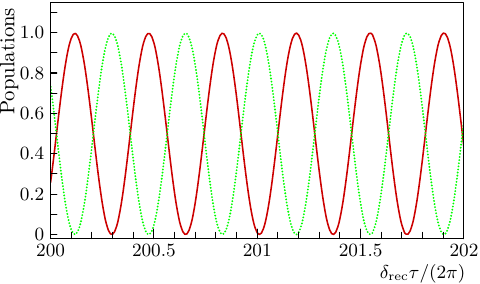}
  \caption{Final populations of the atomic wave-packet components with
    momenta $4\hbar k$ (solid curve) and $-4\hbar k$ (dashed curve) as
    functions of the light-pulse duration $\tau$. The atom--field
    interaction parameters are $\delta_{0}=1.2\delta_{\mathrm{rec}}$
    and $\delta=2.4\delta_{\mathrm{rec}}$, with relative pulse-maximum
    shifts $t_{d,1}=t_{d,3}=0.175$ and $t_{d,2}=t_{d,4}=-0.175$. The
    peak two-photon Rabi frequency is $R_{0}=12\delta_{\mathrm{rec}}$,
    and $\varphi=0$. Initially, the atom is in an equal-amplitude
    superposition of states with momenta $-4\hbar k$ and $4\hbar k$
    with equal amplitudes and zero phases.}
  \label{fig:delta0-2delta-delta-2_4-nm4n4-R-12-tau}
\end{figure}

The interference outcome for the input wave-packet momentum components
also depends on the atom--field interaction duration. For the
interference of the components with momenta $4\hbar k$ and
$-4\hbar k$, the corresponding dependences of the output component
populations on the light-pulse duration are shown in
Fig.~\ref{fig:delta0-2delta-delta-2_4-nm4n4-R-12-tau}. The interaction
parameters are the same as in Fig.~\ref{fig:phi-phi3}. The oscillation
period with respect to pulse duration is approximately
$0.7\pi/\delta_{\mathrm{rec}}$.

Thus, we have shown that by choosing the interaction parameters of an
atom with a four-pulse light field, one can control the interference
of two initial momentum components of an atomic wave packet having
equal magnitudes and opposite directions of momentum. After
interacting with the field, the wave packet contains the same momentum
components, while their populations are determined by the initial
phase difference between the wave-packet components, the difference
$\varphi$ between the light-pulse phase differences, and the
atom--field interaction duration.

\subsubsection{Numerical estimates}
\label{sec:estimation}

To obtain numerical estimates of the required laser intensity, we
consider two examples: a strong transition (rubidium) and a weak
intercombination transition (strontium).

\paragraph{Rubidium.}
The parameters for the
$5^{2}\mathrm{S}_{1/2}\to 5^{2}\mathrm{P}_{3/2}$ transition in
$^{85}\mathrm{Rb}$ are: wavelength $\lambda=780.24$~nm, spontaneous
emission lifetime $\tau_{\mathrm{sp}}=26.63$~ns, spontaneous decay
rate $\gamma/2\pi=5.98$~MHz, saturation intensity
$I_{\mathrm{sat}}=1.64~\text{mW/cm}^{2}$, and recoil frequency
$\delta_{\mathrm{rec}}=\hbar k^{2}/(2M)=2\pi\times
3.86~\text{kHz}$~\cite{Metcalf1999}.

For $R_{0}\approx 10\delta_{\mathrm{rec}}=2\pi\times 38.6$~kHz and
$\Delta_{13}=2\pi\times 100$~GHz, Eq.~\eqref{eq:two-photon} yields
$\Omega_{10}=2\pi\times 88$~MHz. According to
Eq.~\eqref{eq:excited13}, the peak population of the excited state is
$|b_{e,n}^{(1,3)}|^{2}\sim 2\times 10^{-7}$. For a light-pulse
duration of $\tau=400\pi/\delta_{\mathrm{rec}}=51$~ms, the
adiabaticity criterion~\eqref{eq:crit} evaluates to $0.4$, indicating
that the adiabaticity condition is satisfied with a sufficient
margin. This margin can be further increased by raising the
single-photon detuning $\Delta_{13}$ and/or shortening the light-pulse
duration.

Using the relation between the laser intensity and the Rabi frequency,
\begin{equation}
\Omega_{10}= \frac{1}{\tau_{\mathrm{sp}}}
\sqrt{\frac{I}{2I_{\mathrm{sat}}}},
\label{eq:Omega-Int}
\end{equation}
we find the required peak laser intensity:
$I=2I_{\mathrm{sat}}(\Omega_{10}\tau_{\mathrm{sp}})^{2}=0.7~\text{W/cm}^{2}$.

\paragraph{Strontium.}
The parameters for the weak intercombination transition
$^{1}\mathrm{S}_{0}\rightarrow{}^{3}\mathrm{P}_{1}$ in
$^{88}\mathrm{Sr}$ are: wavelength $\lambda=689$~nm, spontaneous
emission lifetime $\tau_{\mathrm{sp}}=21.6~\mu\text{s}$, spontaneous
decay rate $\gamma/2\pi=7.4$~kHz, saturation intensity
$I_{\mathrm{sat}}=3~\mu\text{W/cm}^{2}$, and recoil frequency
$\delta_{\mathrm{rec}}=\hbar k^{2}/(2M)=2\pi\times
4.7~\text{kHz}$~\cite{Katori1999PRL,Ido2000PRA,Ludlow2015RMP}.

For $R_{0}\approx 10\delta_{\mathrm{rec}}=2\pi\times 47$~kHz and
$\Delta_{13}=2\pi\times 1$~GHz, Eq.~\eqref{eq:two-photon} gives
$\Omega_{10}=2\pi\times 9.7$~MHz. According to
Eq.~\eqref{eq:excited13}, the peak population of the excited state is
$|b_{e,n}^{(1,3)}|^{2}\sim 2.3\times 10^{-5}$. For a light-pulse
duration of $\tau=400\pi/\delta_{\mathrm{rec}}=42$~ms, the
criterion~\eqref{eq:crit} equals $0.043$, so the adiabaticity
condition is fulfilled with a wide margin.

From the relation between the laser intensity and the Rabi
frequency~\eqref{eq:Omega-Int}, we obtain the required peak laser
intensity:
\[
I=
2I_{\mathrm{sat}}
(\Omega_{10}\tau_{\mathrm{sp}})^2
\simeq
10~\text{W/cm}^{2}.
\]
Owing to the much narrower natural linewidth of the intercombination
transition, a detuning from resonance on the order of $1$~GHz is
entirely sufficient.

\section{Conclusions}
\label{sec:conclusions}

Based on numerical simulations of the interference of atomic
wave-packet momentum components in the field of two pairs of long
counter-propagating light pulses (in the near-adiabatic regime), we
have shown that interaction parameters suitable for observing
interference can be identified by comparing the evolution of
single-component atomic waves with different initial momenta. The
selection criterion is the coincidence of their final population
distributions or of the dependences of the mean momentum and its
root-mean-square deviation on the field parameters. Across all
interference regimes studied, a necessary condition is that the
carrier frequencies of one pair of counter-propagating light pulses be
equal ($\delta = 2\delta_{0}$). The resulting interference pattern is
robust against variations in the light-pulse amplitude, yet sensitive
to the pulse duration.

The nature of the interference is governed by the presence or absence
of quasienergy degeneracy in the atom--field system. When the
quasienergies are nondegenerate, an initial two-component atomic wave
packet remains two-component after interacting with the field, with
its component populations depending sinusoidally on the initial phase
difference between the wave-packet components, the difference
$\varphi$ between the light-pulse phase differences, and the pulse
duration. When the quasienergies are degenerate, an initial
two-component wave packet evolves into a three-component wave packet
in which two momentum-symmetric components oscillate synchronously
with equal populations whose sum complements the population of the
third component to unity. A distinct regime is half mirror reflection,
where a two-component wave packet with opposite momenta $\pm n\hbar k$
preserves its momentum spectrum after the interaction, while the
component populations are controlled by the phases of the wave packet
and the light fields as well as by the pulse duration.

The period of the interference oscillations with respect to the phase
difference between the initial atomic momentum components is $2\pi$,
whereas with respect to the difference $\varphi$ between the
light-pulse phase differences it equals $8\pi/n$ for an $n$-photon
Bragg transition—twice as large as in the case of interaction with a
single pair of counter-propagating light pulses. This enables
determining the relative phase between the momentum components of an
atomic wave packet either from the measured populations of the output
components or from the phase shift of the interference pattern as
$\varphi$ is varied.

This work was carried out within the framework of Project No.~1.4.~V/210, ``Generation of highly coherent laser fields, development of methods and tools for controlling their characteristics, and investigation of quantum effects in the interaction of atoms, molecules, nano- and microparticles with laser fields with controlled parameters,'' of the National Academy of Sciences of Ukraine.


\begin{thebibliography}{10}

\bibitem{McGuirk2000}
J.~M. McGuirk, M.~J. Snadden, and M.~A. Kasevich.
\newblock Large area light-pulse atom interferometry.
\newblock \emph{Phys. Rev. Lett.} \textbf{85}, 4498 (2000)

\bibitem{Kotru2014}
K.~Kotru, J.~M. Brown, D.~L. Butts, J.~M. Kinast, and R.~E. Stoner.
\newblock Robust Ramsey sequences with Raman adiabatic rapid passage.
\newblock \emph{Phys. Rev. A} \textbf{90}, 053611 (2014)

\bibitem{Kotru2015}
K.~Kotru, D.~L. Butts, J.~M. Kinast, and R.~E. Stoner.
\newblock Large-area atom interferometry with frequency-swept Raman adiabatic
  passage.
\newblock \emph{Phys. Rev. Lett.} \textbf{115}, 103001 (2015)

\bibitem{Chiow2011}
S.-w. Chiow, T.~Kovachy, H.-C. Chien, and M.~A. Kasevich.
\newblock $102\ensuremath{\hbar}k$ Large Area Atom Interferometers.
\newblock \emph{Phys. Rev. Lett.} \textbf{107}, 130403 (2011)

\bibitem{Kovachy2012}
T.~Kovachy, S.-w. Chiow, and M.~A. Kasevich.
\newblock Adiabatic-rapid-passage multiphoton Bragg atom optics.
\newblock \emph{Phys. Rev. A} \textbf{86}, 011606 (2012)

\bibitem{Louie2023}
G.~Louie, Z.~Chen, T.~Deshpande, and T.~Kovachy.
\newblock Robust atom optics for Bragg atom interferometry.
\newblock \emph{New J. Phys.} \textbf{25}, 083017 (2023)

\bibitem{Romanenko2026}
V.~I. Romanenko and L.~P. Yatsenko.
\newblock Bragg scattering of atoms by counter-propagating light pulses robust
  to variations in their pulse areas.
\newblock \emph{Ukr. J. Phys.} \textbf{71}, 283 (2026)

\bibitem{Romanenko2025}
V.~I. Romanenko, N.~V. Kornilovska, and L.~P. Yatsenko.
\newblock Controlling atomic wave interference by counter-propagating light
  pulses of different carrier frequencies.
\newblock \emph{Eur. Phys. J. D} \textbf{79}, 9 (2025)

\bibitem{Shore1990}
B.~W. Shore.
\newblock \emph{{The Theory of Coherent Atomic Excitation}}, volume~1.
\newblock Wiley, New York (1990)

\bibitem{Romanenko2006}
V.~I. Romanenko.
\newblock Stimulated Raman adiabatic passage in phase-fluctuating fields.
\newblock \emph{Ukr. J. Phys.} \textbf{51}, 1054 (2006)

\bibitem{Allen12}
L.~Allen and J.~H. Eberly.
\newblock \emph{{Optical Resonance and Two-Level Atoms}}.
\newblock Courier Corporation (2012)

\bibitem{Shore11}
B.~W. Shore.
\newblock \emph{{Manipulating Quantum Structures Using Laser Pulses}}.
\newblock Cambridge University Press (2011)

\bibitem{Bergmann98}
K.~Bergmann, H.~Theuer, and B.~W. Shore.
\newblock Coherent population transfer among quantum states of atoms and
  molecules.
\newblock \emph{Rev. Mod. Phys.} \textbf{70}, 1003 (1998)

\bibitem{Vitanov17}
N.~V. Vitanov, A.~A. Rangelov, B.~W. Shore, and K.~Bergmann.
\newblock Stimulated Raman adiabatic passage in physics, chemistry, and beyond.
\newblock \emph{Rev. Mod. Phys.} \textbf{89}, 015006 (2017)

\bibitem{Ramsey1950}
N.~F. Ramsey.
\newblock A molecular beam resonance method with separated oscillating fields.
\newblock \emph{Phys. Rev.} \textbf{78}, 695 (1950)

\bibitem{Giltner1995}
D.~M. Giltner, R.~W. McGowan, and S.~A. Lee.
\newblock Theoretical and experimental study of the Bragg scattering of atoms
  from a standing light wave.
\newblock \emph{Phys. Rev. A} \textbf{52}, 3966 (1995)

\bibitem{Romanenko2000}
V.~I. Romanenko and L.~P. Yatsenko.
\newblock Scattering of atoms in a bichromatic field of oppositely propagating
  light pulses.
\newblock \emph{J. Exp. Theor. Phys.} \textbf{90}, 407 (2000)

\bibitem{Landau1932}
L.~D. Landau.
\newblock {Zur Theorie der Energie\"ubertragung II}.
\newblock \emph{Phys. Z. Sowjetunion} \textbf{2}, 46 (1932)

\bibitem{Zener1932}
C.~Zener.
\newblock Non-adiabatic crossing of energy levels.
\newblock \emph{Proc. R. Soc. Lond. A} \textbf{137}, 696 (1932)

\bibitem{Metcalf1999}
H.~J. Metcalf and P.~van~der Straten.
\newblock \emph{{Laser Cooling and Trapping}}.
\newblock Graduate Texts in Contemporary Physics. Springer, New York (1999)

\bibitem{Katori1999PRL}
H.~Katori, T.~Ido, Y.~Isoya, and M.~Kuwata-Gonokami.
\newblock Magneto-optical trapping and cooling of strontium atoms down to the
  photon recoil temperature.
\newblock \emph{Phys. Rev. Lett.} \textbf{82}, 1116 (1999)

\bibitem{Ido2000PRA}
T.~Ido, Y.~Isoya, and H.~Katori.
\newblock Optical-dipole trapping of strontium atoms using the intercombination
  transition.
\newblock \emph{Phys. Rev. A} \textbf{61}, 061403 (2000)

\bibitem{Ludlow2015RMP}
A.~D. Ludlow, M.~M. Boyd, J.~Ye, E.~Peik, and P.~O. Schmidt.
\newblock Optical atomic clocks.
\newblock \emph{Rev. Mod. Phys.} \textbf{87}, 637 (2015)

\end{thebibliography}

\end{document}
